\documentclass[aps,prl,twocolumn,longbibliography,superscriptaddress,floatfix]{revtex4-2}
\usepackage{amsfonts}

\usepackage{overpic}
\usepackage{booktabs} 
\usepackage{listings}
\usepackage{mathtools}
\usepackage{graphicx}
\usepackage{epsfig}
\usepackage{dcolumn}
\usepackage{bm}
\usepackage{amsmath}

\usepackage[utf8]{inputenc}
\usepackage{ulem}
\usepackage{subfigure}
\usepackage{color}
\usepackage{amsthm}
\usepackage{newlfont}
\usepackage{appendix}
\usepackage[breaklinks=true]{hyperref}
\usepackage{breakcites}
\usepackage{textcomp}
\usepackage{multirow}   
\usepackage{amssymb}
\usepackage[american]{babel}
\usepackage{braket}
\usepackage{orcidlink}

\hypersetup{colorlinks=true,linkcolor=blue,citecolor=blue,filecolor=blue,urlcolor=blue,pdfstartview=FitH}

\begin{document}

\title{{\color{black}Two-Step Thermal Melting of a Vortex Lattice Mediated by Impurity in a Bose-Einstein Condensate}}

\author{ Dipasha Chokeda\texorpdfstring{\orcidlink{0009-0001-1255-6415}}}
\email{dipasha.chokeda@res.christuniversity.in}
\affiliation{Center for Quantum Technologies and Complex Systems, Christ University, Bangalore, Karnataka-560029, India}
\author{Rahul Pandit\texorpdfstring{\orcidlink{0000-0003-0948-8834}}}
\email{rahul@iisc.ac.in}
\affiliation{Department of Physics, Indian Institute of Science, Bangalore 560012, India}
\author{Mithun Thudiyangal\texorpdfstring{\orcidlink{0000-0003-4341-6439}}{}}
\email{mithun.thudiyangal@christuniversity.in}
\affiliation{Center for Quantum Technologies and Complex Systems, Christ University, Bangalore, Karnataka-560029, India}

\begin{abstract}
We investigate the temperature-driven, impurity-mediated melting of a two-dimensional vortex lattice in a rotating Bose-Einstein Condensate. Within the framework of the Stochastic Projected Gross-Pitaevskii Equation (SPGPE), we examine the interplay between thermal fluctuations and a random Gaussian impurity landscape in the breakdown of crystalline order. Through ensemble-averaged numerical simulations across the temperature regime of 2 nK to 80 nK, of relevance to recent experiments on cold-atom systems [R. Sharma, \textit{et al.}, Physical Review Letters 133, 143401 (2024)], we track the proliferation of topological defects via Delaunay triangulation. Our analysis uncovers a variety of interesting results, such as the geometric distortion of density profiles, associated with the rapid proliferation of topological defects via the unbinding of dislocation pairs, which drive the system into an intermediate hexatic phase, and their subsequent dissociation into isolated disclinations. By $T = 80$ nK, the ordered Abrikosov lattice has completely collapsed; the transitions follow the two-step Berezinskii-Kosterlitz-Thouless-Halperin-Nelson-Young (BKTHNY) melting, but with finite-size modifications. We demonstrate that our Gaussian impurity landscape significantly accelerates the unbinding of both dislocation pairs and disclinations. We suggest specific means of introducing such an impurity landscape in experiments on cold-atom systems.
\end{abstract}

\maketitle
\textit{Introduction.}---Ultracold atomic gases provide a pristine, highly tunable platform for exploring complex phenomena in many-body physics~\cite{Bloch2008}. The most striking of these phenomena involve a delicate interplay between topology, dimensionality, and thermal fluctuations, often in the presence of localized impurities. This is especially true in two-dimensions ($2\mathrm{D}$), where topological defects, like vortices, dislocations, and disclinations can lead to exotic phases with \textit{quasi-long-range order}. Non-rigorous arguments~\cite{bloch1930theorie,peierls1935quelques,landau1937theory,rice1965superconductivity}, going back to the 1930s, already had hints of the lack of long-range order in one- and two-dimensional ($d=1$ and $d=2$) systems at finite temperatures $T > 0$, if such ordering were to lead to the breaking of a continuous symmetry; these arguments suggested, \textit{inter alia}, that, for $d=2$ and $T>0$, the magnetization $M$ should vanish in an XY model and that long-range crystalline order should be destroyed. Sixty years ago, these arguments were made rigorous by Hohenberg~\cite{Hohenberg1967}, for superfluids and superconductors, by Mermin and Wagner~\cite{MerminWagner1966}, for isotropic Heisenberg or XY models of magnetism, and by Mermin~\cite{mermin1968crystalline}, for crystalline ordering; these rigorous results are now referred to as the Hohenberg-Mermin-Wagner theorem~\cite{Halperin2019}.

Although this theorem implies the absence of strict long-range crystalline ordering, with sharp Bragg peaks, for $d=2$ and $T >0$, it does not rule out quasi-long-range order, i.e., phases that are characterized not by a non-vanishing local order parameter but by power-law decays of correlation functions. This was first shown for the XY model  in
the foundational studies of Berezinskii~\cite{Berezinskii1971} and of Kosterlitz and Thouless~\cite{kosterlitz1973} (BKT), which uncovered a high-$T$ disordered phase, with 
exponentially decaying correlations and unbound vortices, and a low-$T$ phase with power-law correlations and bound vortex-antivortex pairs. The generalization to crystalline ordering in $d=2$ followed soon thereafter in the elegant papers of Halperin and Nelson~\cite{Halperin1978, Nelson1979} and of Young~\cite{young1979melting}. The theory of 
$d=2$ or 2D melting is now called the BKTHNY theory, in which crystals do not undergo a simple first-order melting transition. Instead, there is a low-$T$ phase with bound pairs of dislocations and quasi-long-range crystalline order, an intermediate-$T$ \textit{hexatic} phase with free dislocations, bound pairs of disclinations, and quasi-long-range bond-orientational correlations, and a high-$T$ liquid with no order and exponentially decaying correlations (see Table 1 in Ref.~\cite{strandburg1988two}). Thus, the  BKTHNY theory leads to two-step melting: first there is a transition, driven by the unbinding of dislocations, from a phase with quasi-long-range positional order to the hexatic phase; the second transition, precipitated by the unbinding of disclinations, leads to the melting of the hexatic phase into an isotropic liquid. 
\begin{figure*}[htbp!] 
    \centering
    \includegraphics[trim={7cm 5cm 0cm 0cm}, clip, width=\textwidth]{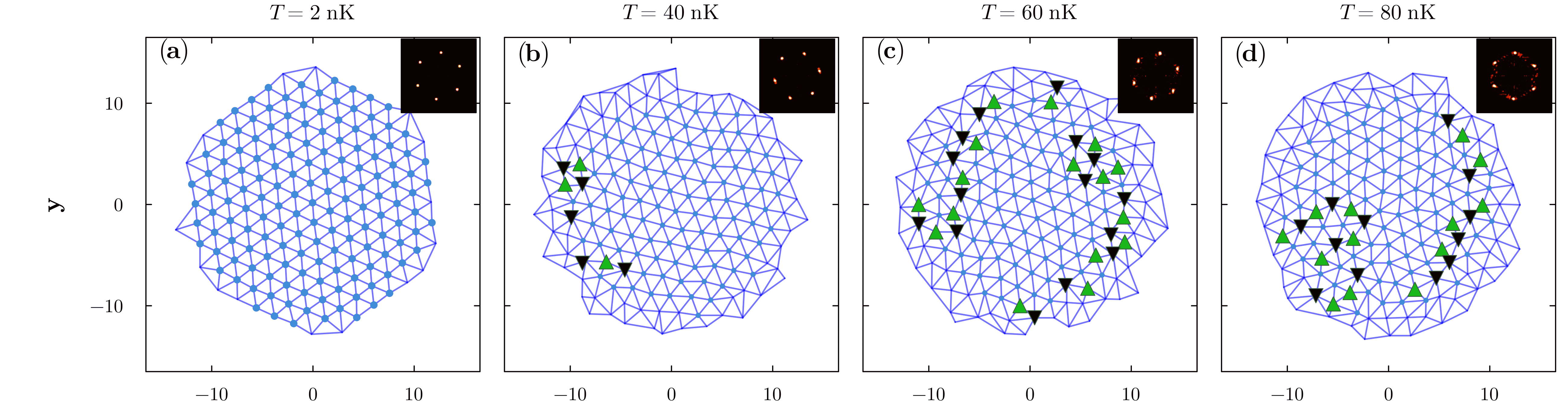}
    \vspace{-1.5cm} 
    \includegraphics[trim={8.5cm 0cm 0cm 1.5cm}, clip, width=\textwidth]{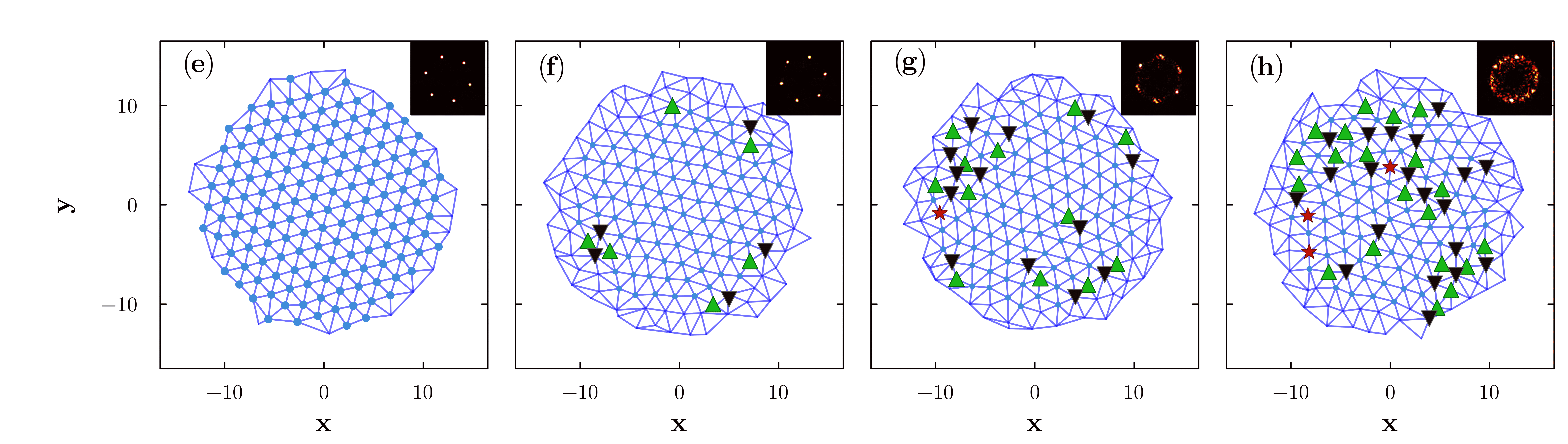}
    \vspace{0.8cm} 
    \caption{(Color online) Topological defect mapping of vortex lattices in a trapped Bose-Einstein Condensate via Delaunay triangulation for $T = 2$--$80$ nK. Here, $z$ represents the coordination number and $N_{\mathrm{imp}}$ is the number of impurities.
\textbf{(Top row)} Pristine system exhibiting a perfect Abrikosov lattice ($z=6$, blue circles) at low temperatures, with thermal defects proliferating as $T$ increases. 
\textbf{(Markers)} Dislocations (bound 5-7 pairs) are denoted by green up-triangles ($z=5$) and black down-triangles ($z=7$). Free disclinations are marked by red stars, and higher-order defects by orange ovals. 
\textbf{(Bottom row)} System with a random Gaussian impurity landscape ($N_{\mathrm{imp}}=80$). Impurity pinning perturbs the lattice, significantly accelerating the unbinding of dislocations into free disclinations (evident at $80$ nK). 
\textbf{(Insets)} Normalized static structure factor $|S(\mathbf{k})|$, where the transition from discrete Bragg peaks to azimuthal smearing corroborates the melting transition. 
Parameters: $\mu_i = 0.5\epsilon_0$, $\mu_f = 3.5\epsilon_0$, $\Omega = 0.979\omega_r$, and $V_0 = 3 \hbar\omega_r$, with the trap zero-point energy $\epsilon_0 = 1.0 + 0.5(\omega_z/\omega_r) \approx 1.32 \hbar\omega_r$.}
    \label{fig:vortex_triangulation_comparison}
\end{figure*}

Although signatures of intermediate hexatic fluids have been observed in soft-matter platforms such as two-dimensional colloidal monolayers~\cite{zahn1999,han2008}, an entirely disorder-free verification of a hexatic phase, in quantum superfluids, remains highly desirable \cite{gifford2008}. Not surprisingly, this is a research frontier. Indeed, the first experimental observation of the thermal melting of a vortex lattice has been reported recently in a rotating quasi-two-dimensional (quasi-2D) superfluid Bose gas~\cite{sharma2024thermalmeltingvortexlattice}; this is supported by the simulations of Refs.~\cite{bradley2008bose,bereta2026,Amette2025}. 

 We initiate an exploration of the effects of artificial pinning potential, which mimic natural impurities and are expected to alter such sequential melting. A Bose-Einstein condensate (BEC) offers highly tunable environments for pinning potentials that can be introduced in a controlled manner via optical speckles~\cite{fort2005,lye2005,pin2005}. Such disorder-induced pinning can alter the lattice geometry~\cite{PhysRevLett.97.240402,PhysRevLett.104.050404,Sato2007,mithun2014}, actively tune the transport properties~\cite{316q-596d}, and can also lead to two-step melting ~\cite{mithun2016,mithun2024binary,Snoek2006}. Indeed, such melting need not be temperature driven, but may be driven by rotation in the presence of impurities~\cite{mithun2018signatures}, in close analogy with experiments on a type-II superconductor~\cite{ganguli2015disordering}.

In this Letter, we investigate numerically the effects of disorder on such melting, suggest experiments that can uncover such effects in rapidly rotating superfluids, and re-emphasize the importance of finite-size effects in such investigations. We use the framework of the Stochastic Projected Gross-Pitaevskii Equation (SPGPE)~\cite{Blakie2008} to examine the interplay of thermal fluctuations and random pinning potentials, in the destruction of ordering in a rotating 2D Bose superfluid. To mimic the experiments of Ref.~\cite{sharma2024thermalmeltingvortexlattice}, we choose parameters that are relevant for an ultra-cold gas of $^{87}$Rb atoms in  the temperature range $2-80$ nK. We track the proliferation of topological defects via a Delaunay triangulation. Our analysis reveals that the two-step BKTHNY melting mechanism persists, but with finite-size effects. We demonstrate that the introduction of a Gaussian impurity landscape significantly accelerates the unbinding of both dislocation pairs and free disclinations.

\textit{Theoretical Model.}---
A paradigmatic system for analyzing spontaneous translation-rotation symmetry breaking and topological defect dynamics is the Abrikosov vortex lattice in rotating superfluids~\cite{AboShaeer2001, Cooper2008}. We model a rotating, quasi-two-dimensional $^{87}$Rb BEC of atomic mass $m$, confined in a radial harmonic trap $V_{\mathrm{trap}}(r) = \frac{1}{2}m\omega_r^2 r^2$. The trap frequencies are $(\omega_r, \omega_z) = 2\pi \times (8.3, 5.3)$ Hz, and the rotation frequency is $\Omega = 0.979\omega_r$. Following the regime established in Ref.~\cite{bradley2008bose}, the rapid rotation weakens the effective radial confinement, rendering the system progressively more two-dimensional. Consequently, we model the dynamics by projecting the system onto a two-dimensional subspace. To capture thermal fluctuations and structural dynamics, the time evolution of the condensate field $\psi(\mathbf{r}, t)$ is governed by the following Stochastic Projected Gross-Pitaevskii Equation (SPGPE):
\begin{equation}
    d\psi = \mathcal{P} \Big\{ -i \mathcal{L}_{GP} \psi \, dt + \gamma (\mu - \mathcal{L}_{GP}) \psi \, dt + dW \Big\},
    \label{eq:spgpe_field}
\end{equation}
where $\gamma = 0.01$ is the dimensionless dissipation rate, $\mu$ is the chemical potential, and the Gross-Pitaevskii operator is $\mathcal{L}_{GP} = H_0 + V_{\mathrm{imp}}(\mathbf{r}) + u_{\mathrm{2D}}|\psi|^2$. Here, $u_{\mathrm{2D}}$ represents the effective two-dimensional interaction parameter, and the bare Hamiltonian is $H_0 = -\frac{\hbar^2}{2m}\nabla^2 + V_{\mathrm{trap}}(r) - \Omega L_z$,  in the rotating frame, with $\hbar$ the reduced Planck constant, $\nabla^2$ the two-dimensional Laplacian, and $L_z$ the $z$-component of the angular momentum operator. The projection operator $\mathcal{P}$ restricts the dynamics to a coherent low-energy region defined by a cutoff $E_{\mathrm{cut}} = 5.0 \hbar\omega_r$. The zero-mean complex Gaussian white noise $dW(\mathbf{r}, t)$ dictates thermal fluctuations at the reservoir temperature $T$; it satisfies the fluctuation-dissipation theorem because $\langle dW^*(\mathbf{r}, t) dW(\mathbf{r'}, t) \rangle =2 \gamma k_B T \delta(\mathbf{r}-\mathbf{r'}) dt$, where $k_B$ is the Boltzmann constant.\\
A BEC, subjected to synthetic gauge fields or mechanical rotation, provides an impurity-free platform [$V_{\mathrm{imp}} = 0$] for studying rotating vortex matter~\cite{Fetter2009}. We contrast such a pristine platform, which naturally favors the formation of a regular triangular Abrikosov lattice, with a disordered arrangement that is similar to patterns found in weakly pinned Type-II superconductors~\cite{ganguli2016}. To reduce the effects of the pinning potential experienced by the vortices at the periphery of the condensate, resulting from the inhomogeneity of the trapped condensate, we utilize a static impurity landscape $V_{\mathrm{imp}}(\mathbf{r})$ weighted by the analytical Thomas-Fermi (TF) density of the condensate.

This enhances the effect of the impurities in the bulk; and their influence tapers off smoothly near the boundary.
The disordered potential we employ comprises $N_{\mathrm{imp}} = 80$ random Gaussian obstacles with peak amplitude $V_0 = 3.0 \hbar\omega_r$ and width $\sigma_{\mathrm{imp}} = 0.8 l_r$, where $l_r = \sqrt{\hbar/m\omega_r}$ is the radial harmonic-oscillator length. To ensure a well-distributed disorder field without nonphysical clustering, the spatial coordinates $\mathbf{r}_i$ of the impurities are generated using a rejection criterion with minimal separation $d_{ij} \ge 2\sigma_{\mathrm{imp}}$, under a fixed random seed; the explicit mathematical formulation is provided in the End Matter~\ref{fig:impurity_potential}. 

We obtain vortex nucleation via a rapid quench as follows: The system is initialized as a non-interacting thermal gas at $T_0 = 12\text{ nK}$ and $\mu_0 = 0.5 \epsilon_0$, with $\epsilon_0 = 1 + \omega_z / 2\omega_r$ the dimensionless zero-point energy. At the initial time $t=0$, the system is quenched to the final target temperatures $T \in [2, 80]\text{ nK}$ and $\mu_f = 3.5 \epsilon_0$. To ensure statistical robustness, all physical observables are calculated as ensemble averages over 40 independent noise realizations for each temperature. Statistics for 20 ensemble averages and the details of our numerical model are provided in the Supplemental Material refer figure~\ref{fig:20run_linear}.\\
   \textit{Lattice Melting and the Structure Factor.}---The progression of vortex-lattice melting in our system can be surmised from the Delaunay-triangulated images in Fig.~\ref{fig:vortex_triangulation_comparison} (the corresponding real-space density profiles are provided in the Supplemental Material~\ref{fig:density_evolution1}).  In our \textit{finite-size} simulations, with a clean trap, the condensate in the bulk forms a perfect, 6-fold coordinated Abrikosov lattice at low temperatures [$T = 2$ nK in Fig.~\ref{fig:vortex_triangulation_comparison} (a)], which is confirmed by the normalized static structure factor $S(\mathbf{k})$, shown in the inset; this displays the 6-fold symmetry of the low-$T$ crystal~\footnote{This is not a violation of the Hohenberg-Mermin-Wagner theorem; had we had an infinitely large simulation domain, we would have found quasi-long-range order with power-law (and not delta-function) peaks in $S(k)$ [see, e.g., Ref.~\cite{weling1983phonon,schneider2014suppression}]. In the remainder of this paper, we will continue to use the term crystal, with the understanding that the configurations appear crystalline only because we have a finite system.}.  As the temperature rises, this two-dimensional crystal does not melt through a single first-order transition; instead, it undergoes a sequential, two-step melting process governed by the BKTHNY theory of topological defect unbinding.\\ 
   Both the Gaussian impurity landscape and thermal fluctuations can destroy crystalline order. Thermal or disorder-induced destruction of such order has been studied widely [see, e.g., Ref.~\cite{sandeep2014} for the former and Ref.~\cite{Kasamatsu2006} for the latter].  
   The interplay of thermal fluctuations and quenched disorder and their roles in the destruction of such crystalline order has been studied in the context of vortex glasses~\cite{PhysRevB.61.R14928}, inverse melting~\cite{duhan2025inverse},
   and colloidal crystals~\cite{herrera2009,deutschlander2013two}.\\

\begin{figure}[htbp]
    \centering
    
    \includegraphics[trim={14cm 0cm 0cm 7cm}, clip,width=0.5\textwidth]{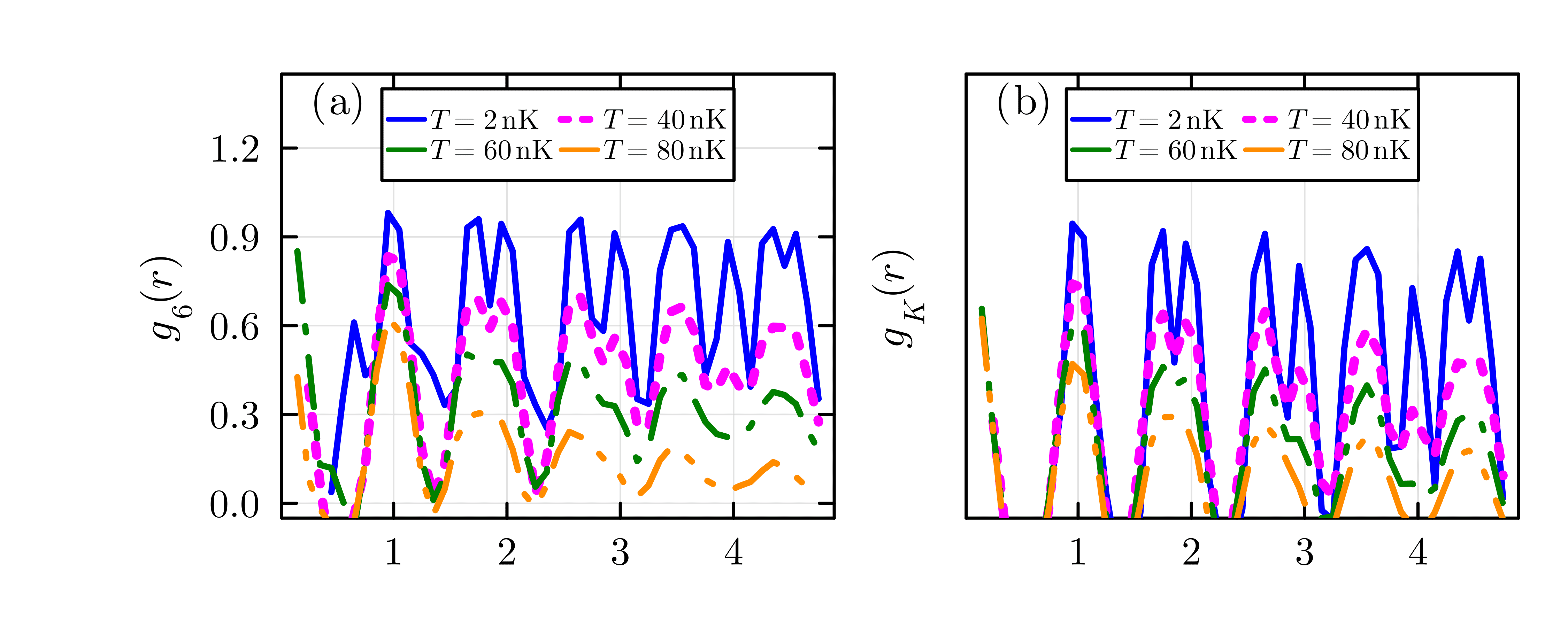}

    \vspace{-0.65cm}

     \includegraphics[trim={14cm 0cm 0cm 6cm}, clip,width=0.5\textwidth]{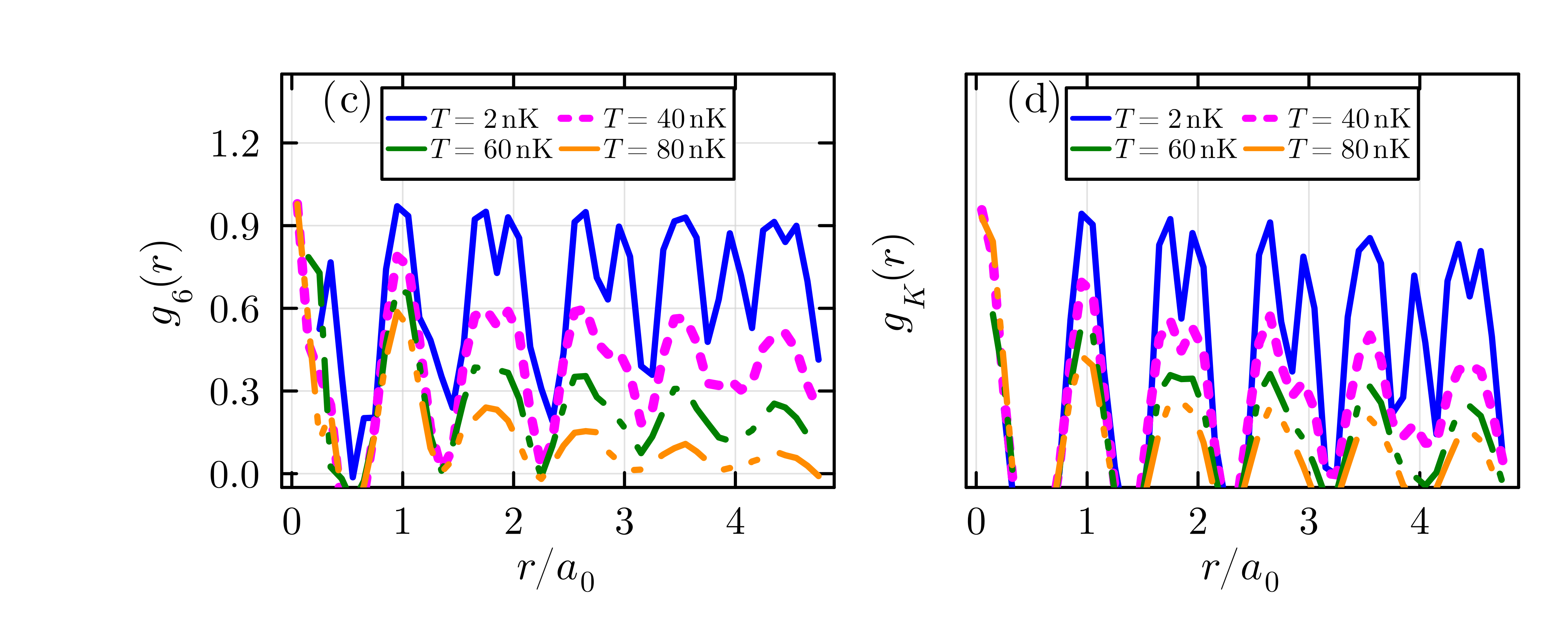}
     \vspace{-1cm}

\caption{Structural signatures of thermal melting for vortex lattices in the absence and presence of pinning impurities. Panels (a) and (b) display the  bond-orientational correlation function $g_6(r)$ and translational correlation function $g_K(r)$ respectively for a system without any impurity and panels (c) and (d) with a pinning impurity. Spatial separations are normalized by the average lattice constant $a_0$. All correlation functions and spectral profiles are obtained by ensemble-averaging over $40$ independent stochastic seed realizations. }
  \label{fig:correlations1}
  
\end{figure}
   Our study of the interplay of disorder and thermal fluctuations in model~\eqref{eq:spgpe_field} uncovers a variety of interesting results.
   We find, e.g., that, as the temperature increases toward $T = 80$ nK, the density profiles in Fig.~\ref{fig:density_evolution1} reveal significant geometric distortion. This distortion is associated with the rapid proliferation of topological defects via the unbinding of dislocation pairs (which drives the system into an intermediate hexatic phase) and their subsequent dissociation into isolated disclinations. By $T = 80$ nK, the ordered Abrikosov lattice has completely collapsed. The orientational symmetry in reciprocal space vanishes simultaneously, leaving an isotropic ring in the structure factor, which is characteristic of a highly disordered lattice.\\
    To verify explicitly that our results are not artifacts of ensemble-averaging over independent thermal states, we also use the following sequential thermal quench protocol: We pass the equilibrium wavefunction of the $2$ nK solid directly into the subsequent heating steps and track the continuous, thermally induced unbinding of these defects. This dynamic tracking perfectly corroborates our static ensemble-averaged results (see Fig.~\ref{fig:vortex_melting} in the Supplementary Material, which also gives the complete protocol and phase mapping).\\

\textit{Defect Proliferation and Triangulation.}---To map the breakdown of crystalline order explicitly, we perform a Delaunay triangulation of the vortex cores (Fig.~\ref{fig:vortex_triangulation_comparison}) and categorize them by their coordination number $z$ [see also Ref.\cite{Lee2016}]. At low temperatures ($T=2$ and $40$ nK), our system forms a $6$-fold coordinated triangular array ($z=6$); this is corroborated by six sharp Bragg peaks in the static structure factor. As the temperature increases to $80$ nK, thermal fluctuations cause vortices to wander, nucleating bound dislocation pairs, which eventually dissociate into free, isolated disclinations (unpaired $z=5$ or $z=7$ defects), completely disorganizing the triangulation mesh. This proliferation of bulk defects destroys long-range positional order;
and it is mirrored in reciprocal space by the smearing of discrete Bragg peaks into a continuous azimuthal ring, a definitive mark of a disordered phase. Thus, thermal fluctuations gradually weaken the sixfold orientational symmetry of the vortex lattice.\\ 
Classical models with rigid pinning sites can lead to an abrupt melting transition that bypasses intermediate topological phases~\cite{jami2023effectdisorderphasestwodimensional,dutta2026enigma}.
In contrast, our study demonstrates that, for a weak impurity potential, the thermally driven two-step BKTHNY melting survives. Although our soft impurity potential catalyses and accelerates dislocation unbinding, it does not destroy phase coherence as strongly as rigid pinning sites. Furthermore, we confirm the same for rotation-driven melting~\cite{mithun2018signatures}.

\begin{figure}[htbp]
    \centering
    
\includegraphics[width=\columnwidth, trim=0 1cm 0 3cm, clip]{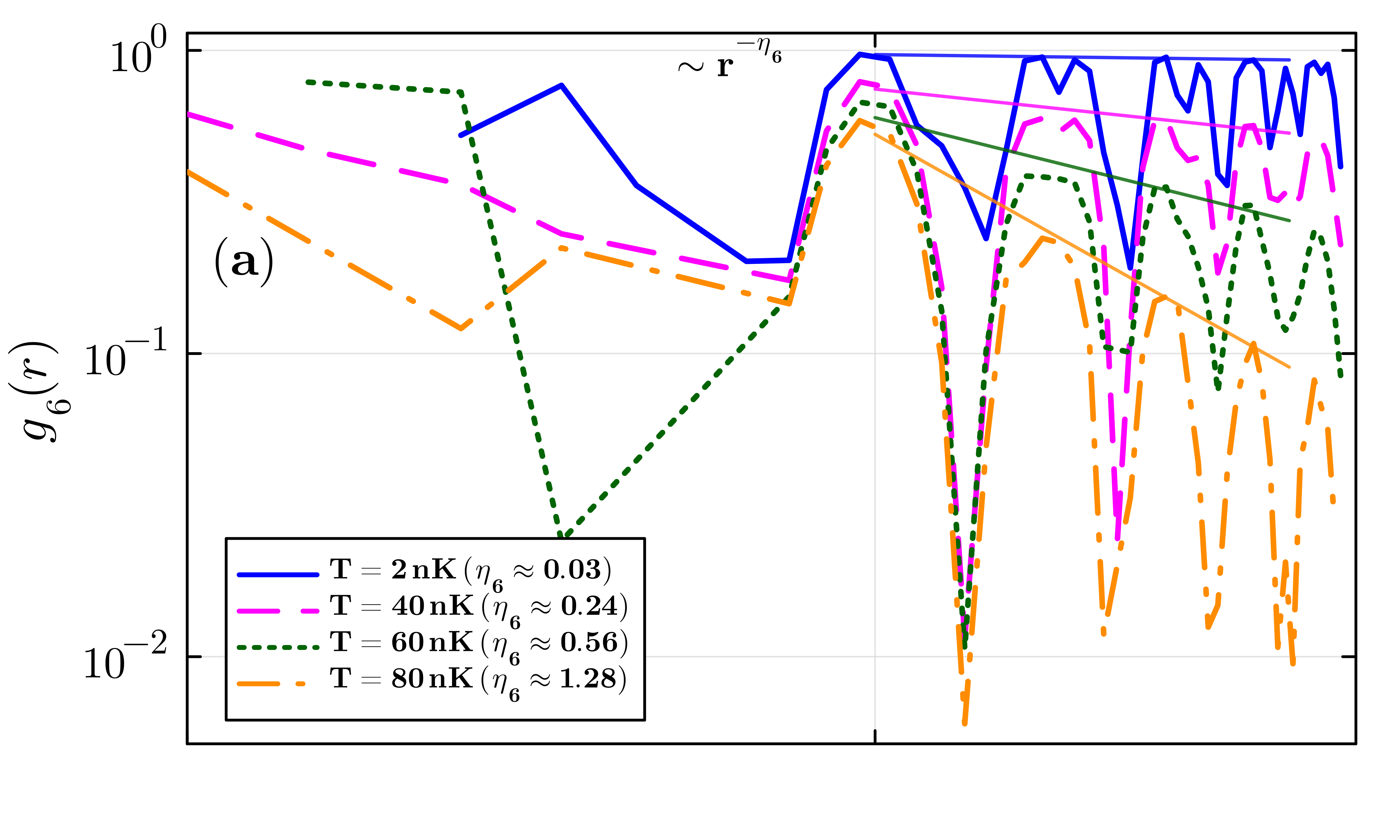}\\
    \vspace{-0.4cm}
    \includegraphics[width=\columnwidth, trim=0 0.4cm 0 3cm, clip]{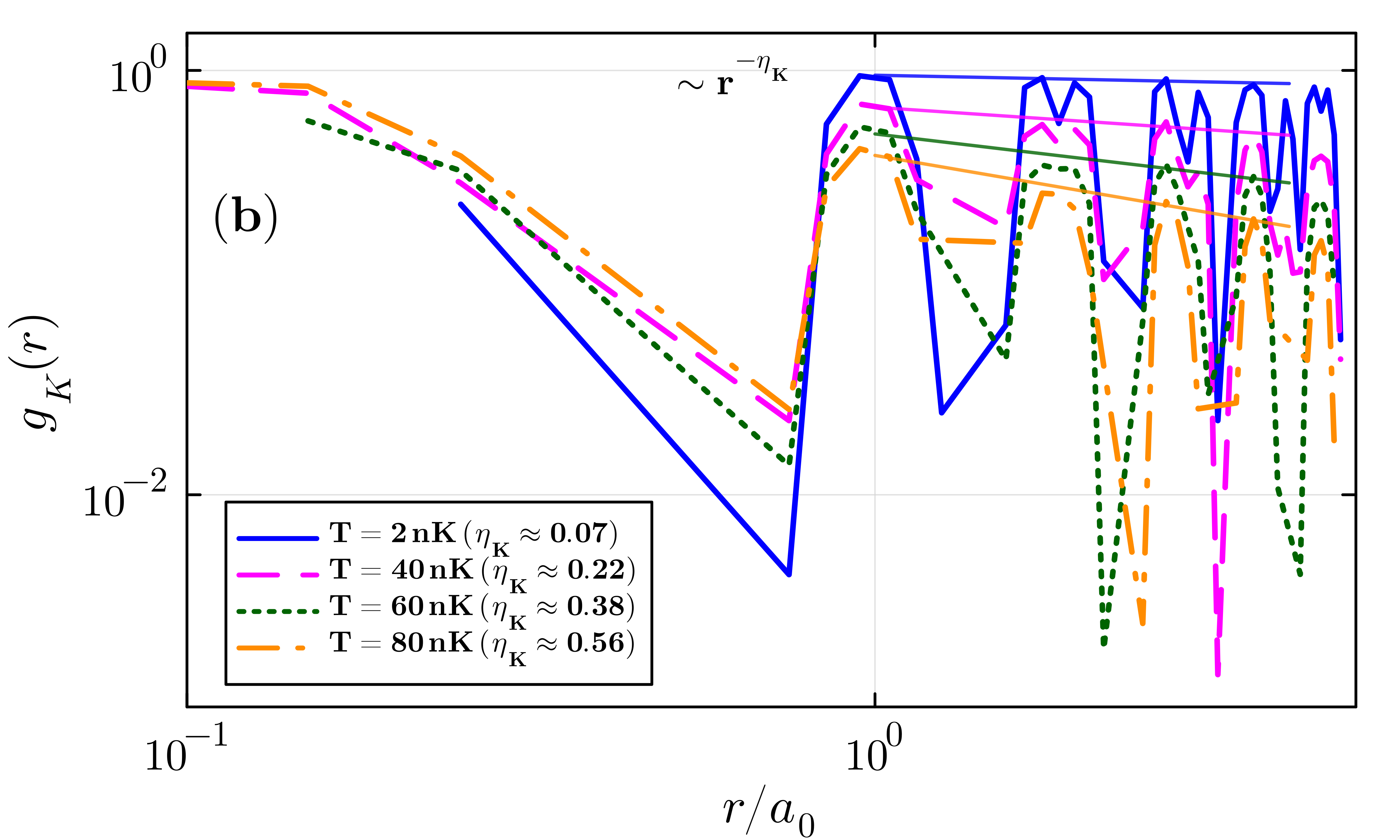}
    \vspace{-0.8cm}
    \caption{Log-log plots of spatial correlation functions highlighting characteristic algebraic-decay regimes in the presence of a pinning impurity. (a) Plots of the bond-orientational correlation function $g_6(r)$ versus the normalized distance $r/a_0$; the power-law scaling relation $\sim r^{-\eta_6}$ yields the orientational exponent $\eta_6$; the transition from the hexatic phase to an isotropic liquid occurs when $\eta_6 = 1/4$ [see Ref.~\cite{strandburg1988two}]. (b) Plots of the translational correlation function $g_K(r)$ against $r/a_0$; the power-law scaling relation $\sim r^{-\eta_K}$ yields the exponent $\eta_K$; the solid-to-hexatic transition occurs at $\eta_K = 1/3$. 
    The effective algebraic-decay exponents, $\eta_6$ and $\eta_K$, are extracted directly from the local (log-log) slopes of the correlation data within the scaling regime at different temperatures ($T = 2\text{ nK}$, $40\text{ nK}$, $60\text{ nK}$, and $80\text{ nK}$) and are given in their respective panel legends.}
    \label{fig:correlation_functions_imp}
\end{figure}

\textit{Spatial Correlation Functions.}---The low-$T$ phases and the melting transitions we consider are best characterized by the well-known positional and orientational correlation functions $g_K(r)$ and $g_6(r)$, respectively. These are defined precisely in Eq.~\eqref{eq: g6} in the Supplementary Material; and plots for illustrative parameter values are given in Fig.~\ref{fig:correlations1}. Although our simulations are carried out on small domains, motivated by the experiments of Ref.~\cite{sharma2024thermalmeltingvortexlattice}, our results are in consonance with the BKTHNY theory. In particular, we find that the intermediate hexatic phase is uniquely characterized by an exponential decay of $g_K(r)$
   alongside an algebraic (power-law) decay of $g_6(r)$. At low temperatures ($T \simeq 2$ nK), $g_6(r)$ remains flat, indicating true long-range orientational order characteristic of a 2D crystal. In the intermediate-temperature regime ($T = 60$ nK), $g_K(r)$ decays rapidly because of proliferating dislocations, but $g_6(r)$ exhibits a slow algebraic decay. At $T = 80$ nK, disclination unbinding causes both these correlation functions to decay exponentially, as they should in the disordered phase.

These phase boundaries are identified classically via the algebraic-decay exponents $\eta_K$ and $\eta_6$ [with $g_K(r) \propto r^{-\eta_K}$
and $g_6(r) \propto r^{-\eta_6}$ ]\cite{strandburg1988two}. The solid-to-hexatic transition is marked by the positional exponent reaching a critical bound of $\eta_K = 1/3$, whereas the subsequent melting into an isotropic liquid occurs when the orientational exponent reaches $\eta_6 = 1/4$. However, because the correlation functions deviate from a strict algebraic decay law at specific intermediate regimes, most notably around $T = 60\text{ nK}$, we extract an effective exponent, directly from the local log-log slopes. Tracking this effective exponent allows us to capture and verify these universal-transition thresholds, as we illustrate in Fig.~\ref{fig:correlation_functions_imp}. Both the observed solid-to-hexatic crossover ($\eta_K = 1/3$ near $T \simeq 60~\mathrm{nK}$) and the outside-in progression of defect proliferation approximately agree with the BKTHNY predictions for rotating Bose gases~\cite{gifford2008} [evaluated using the finite-temperature classical-field central density (see Supplemental Material and Ref. table~\ref{tab:baym_comparison})].\\
\\
\textit{Discussion and Conclusions.}--- We have used the SPGPE framework to elucidate the interplay between finite-temperature fluctuations and a Gaussian impurity potential in the melting of a vortex lattice. In
the absence of impurities, this melting proceeds via the two transitions in the BKTHNY theory~\cite{strandburg1988two}. We have shown that a random Gaussian pinning landscape alters these transitions insofar as the impurities frustrate the Abrikosov lattice by accelerating the unbinding of topological defects and systematically lowering the critical temperatures required for the phase transitions. Our numerical results show that the impurity-mediated acceleration of defect unbinding in the condensate is reminiscent of the disorder-induced melting of vortex matter in weakly pinned type-II superconductors~\cite{ganguli2015disordering,ganguli2016}. 

Although simulations with vortex lattices, larger than those we consider, would  ameliorate finite-size artifacts and edge effects, such simulations come with prohibitive computational costs and bottlenecks. To assess the sensitivity of our results to finite-size effects, we have decreased the lattice size in our simulations and still found qualitatively similar transition, but with fewer disclinations [Fig.~\ref{fig:supp_density}]. Note that an increase in the size of the simulation domain requires that we enlarge the spectral basis significantly to capture the thermal reservoir accurately; this fundamental numerical limitation has been highlighted recently in classical-field studies of rotating superfluids~\cite{bereta2026}. Our simulated mesoscopic system represents the current optimal balance between a faithful resolution of the defect-unbinding dynamics and numerical tractability. Given the sizes accessible to our simulations, we concentrate not on the phase transitions, which require an exhaustive finite-size-scaling analysis, but rather we provide a framework that we have designed to model recent experiments in ultra-cold atom systems, both pristine and with weak disorder. In particular, our simulated system sizes are easily accessible in ultra-cold-atom experiments \cite{sharma2024thermalmeltingvortexlattice,AboShaeer2001,PhysRevLett.89.100403}, so our study provides a realistic emulation of current laboratory systems. Moreover, such experiments offer precise control over parameters such as trap frequencies, atom numbers, temperature, and pinning potential strength \cite{doi:10.1126/science.aat5718,nzvm-3mmb,PhysRevLett.134.083402,PhysRevLett.97.240402}. Future experimental extensions could possibly adapt advanced diagnostics used to probe thermal expansion and melting transitions in alkali-metal nanoparticles~\cite{haridy2026} and spectroscopic methods proposed for Bose polarons~\cite{comaron2025} to characterize the condensates we consider.

The Gaussian-impurity landscape can be synthesized in cold-atom experiments using optical-speckle potentials or precisely projected tailored light fields via Digital Micromirror Devices (DMDs)~\cite{316q-596d}. This allows for dynamic, real-time control over the strength of the disorder, paving the way for targeted experimental verification of the melting dynamics we have uncovered. Spatial disorder and artificial pinning potentials have emerged as important tools for controlling vortex matter, where even a single pinning site can dictate the melting dynamics of a vortex lattice~\cite{mithun2016}, a capability recently extended to tune structural configurations in binary condensates~\cite{mithun2024binary}. At sufficiently strong disorder, this pinning can entirely arrest defect dynamics at low temperatures, freezing the system into a rigid, amorphous configuration known as the vortex glass~\cite{PhysRevResearch.7.013160}. Furthermore, the implications of our study, in the presence of impurities, extend beyond cold-atom platforms to solid-state systems, specifically type-II superconductors. In traditional solid-state materials, the observation of pure, fluctuation-driven thermal melting of Abrikosov vortex arrays is severely hindered by inherent material impurities and grain boundaries~\cite{Blatter1994, duhan2023structure}. Although signatures of intermediate hexatic fluids have been observed in weakly pinned superconducting thin films~\cite{roy2019melting}, our tunable impurity potential allows us to study such fluids in a variety of systems ranging from superconductors~\cite{ganguli2016} to superfluids.\\

\textit{Acknowledgments.}---The authors gratefully acknowledge Anusandhan National Research Foundation (ANRF), Government of India, for the financial support through the Prime Minister Early Career Research Grant with Grant No. ANRF/ECRG/2024/003150/PMS, and Christ University for funding the research through the seed grant, Sanction No. CU-ORS-SM-24/94.
RP thanks the ANRF for support as a National Science Chair.

%
\bibliographystyle{apsrev4} 
\bibliography{reference1}
\clearpage

 \section*{End Matter}\label{sec: end matter}
 \textit{Thomas-Fermi Weighted Impurity Landscape.}---\label{sec:dynamic_impurity_supp}
To investigate the localized melting dynamics of the rotating vortex lattice, we introduce a static, density-weighted impurity landscape. Unlike rigid static optical lattices which act as fixed external obstacles, our model employs a weighting scheme where the effective interaction strength of a random distribution of impurities is proportional to the analytical Thomas-Fermi (TF) density of the condensate. This approach ensures that the impurity potential is time-independent and avoids unphysical singularities at vortex cores, providing a stable energy landscape for investigating structural transitions.

\begin{figure}[htbp]
    \centering
    \includegraphics[width=0.5\textwidth]{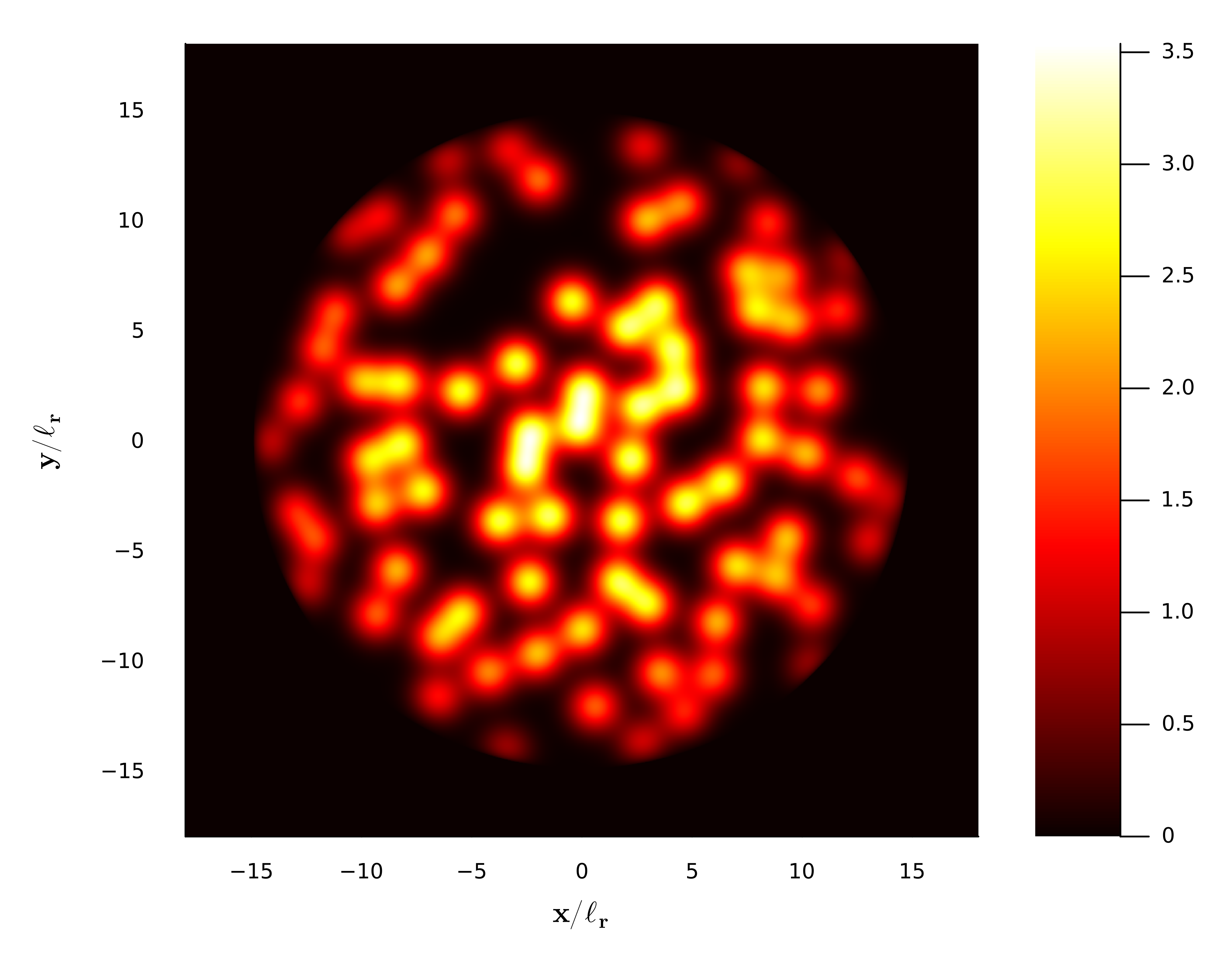}
    \caption{(Color online) The disorder potential $V_{\mathrm{imp}}(\mathbf{r})$ weighted by the analytical Thomas-Fermi profile. Individual Gaussian defects have a width of $\sigma_{\mathrm{imp}} = 0.8$ and satisfy the $2\sigma_{\mathrm{imp}}$ separation criterion (see text). }
    \label{fig:impurity_potential}
\end{figure}

The dimensionless effective impurity potential $V_{\mathrm{imp}}(\mathbf{r})$ is constructed using a spatial envelope weighted by the normalized analytical Thomas-Fermi profile. This ensures that the impurities couple most strongly to the dense bulk of the condensate at the center of the trap, while their influence smoothly tapers off towards the Thomas-Fermi boundary. The exact form of the potential is defined as:
\begin{equation}\
    V_{\mathrm{imp}}(\mathbf{r}) = \left[ V_0 \sum_{j=1}^{N_{\mathrm{imp}}} \exp\left(-\frac{|\mathbf{r} - \mathbf{r}_j|^2}{2\sigma_{\mathrm{imp}}^2}\right) \right] \times \mathcal{W}_{\mathrm{TF}}(\mathbf{r})\,;
    \label{eq:dynamic_impurity_supp}
\end{equation}
and its spatial distribution is visualized in the resulting potential landscape (Fig.~\ref{fig:impurity_potential}).  $V_{\mathrm{imp}}(\mathbf{r})$ is expressed in units of $\hbar\omega_r$. Here, the static weighting factor $\mathcal{W}_{\mathrm{TF}}(\mathbf{r})$ is derived from the normalized TF wave function:
\begin{equation}
    \mathcal{W}_{\mathrm{TF}}(\mathbf{r}) = \sqrt{\max \left( 1 - \frac{r^2}{R_{\mathrm{TF}}^2}, 0 \right)}\,,
\end{equation}
where $r = |\mathbf{r}| = \sqrt{x^2 + y^2}$ denotes the radial distance from the center of the harmonic trap. The constant parameter $V_0 = 3.0$ dictates the maximum dimensionless energy barrier of the defects at the trap center. The Thomas-Fermi radius $R_{\mathrm{TF}} = \sqrt{2\mu / (1 - \Omega^2)}$ defines the boundary of the condensate cloud in the rotating frame. 

The landscape consists of $N_{\mathrm{imp}} = 80$ discrete impurities. To prevent unphysical clustering and ensure a well-distributed disorder field, the fixed spatial coordinates $\mathbf{r}_j = (x_j, y_j)$ are generated using a rejection criterion requiring a minimum separation of $d_{ij} \ge 2\sigma_{\mathrm{imp}}$. The parameter $\sigma_{\mathrm{imp}} = 0.8$ determines the radial standard deviation (spatial width) of each individual Gaussian defect. To ensure a consistent physical geometry, when comparing different temperatures, the spatial configuration of the impurities $\{ \mathbf{r}_j \}$ is generated using a fixed random seed. 
    \label{sec:end_matter_finite_size}

\begin{figure}[h!]
    \centering
    \includegraphics[trim={2cm 14cm 0cm 1cm}, clip, width=\columnwidth]{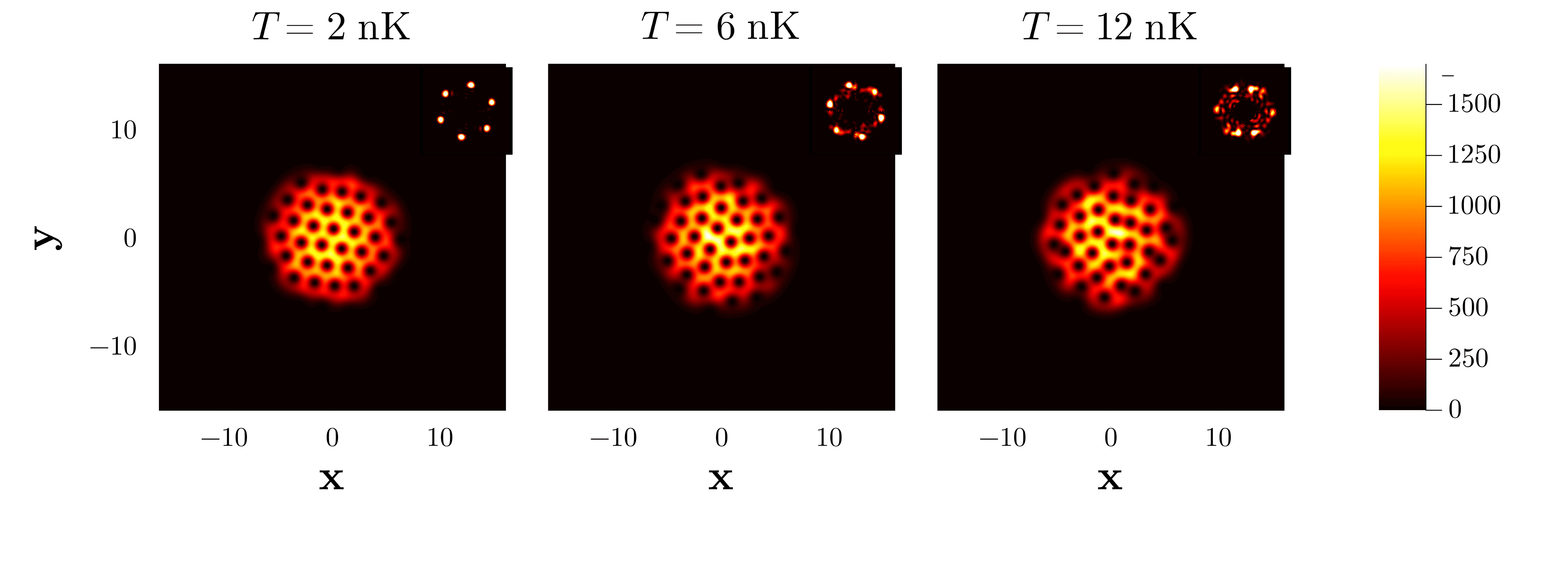}
    \vspace{-1.6cm} 
    \includegraphics[trim={2cm 0cm 0cm 4cm}, clip, width=\columnwidth]{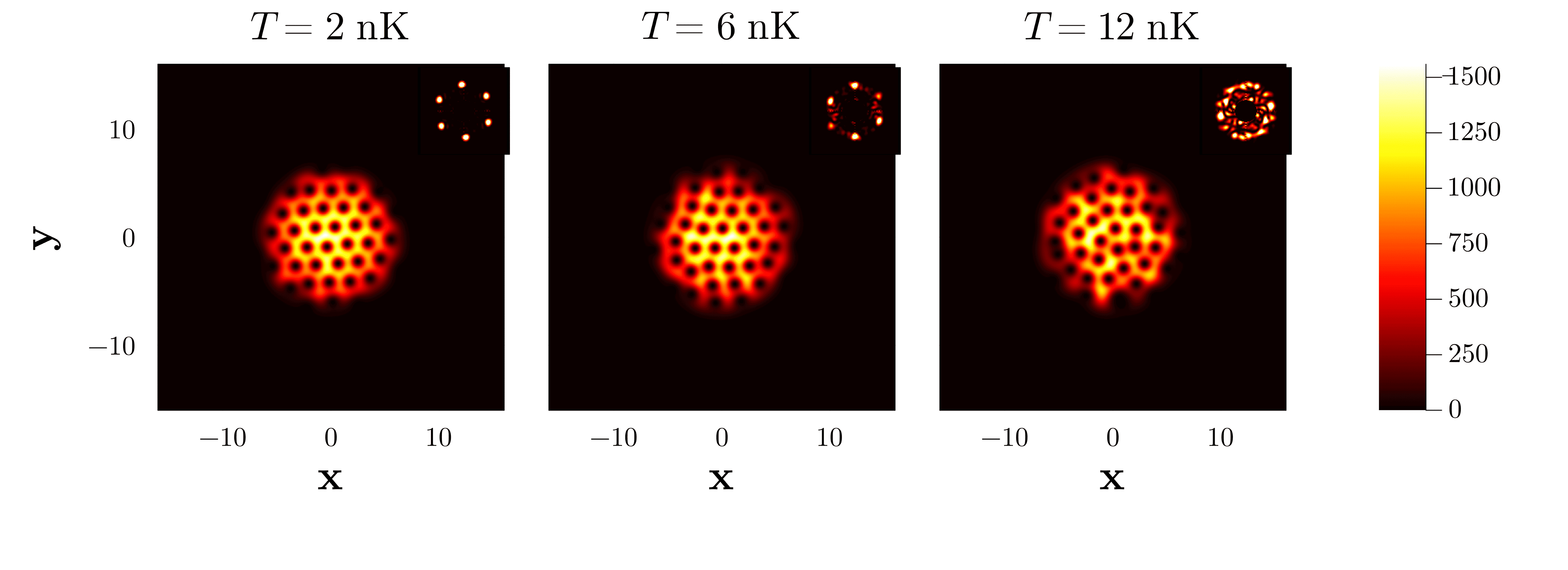}
    \vspace{0.4cm}
    \caption{(Color online) Real-space density distributions of the trapped Bose-Einstein condensate at varying temperatures for (top) pristine and (bottom) impurity-pinned configurations.}
    \label{fig:supp_density}
\end{figure}

\begin{figure}[h!]
    \centering
    \includegraphics[trim={9cm 2cm 0cm 2cm}, clip, width=\columnwidth]{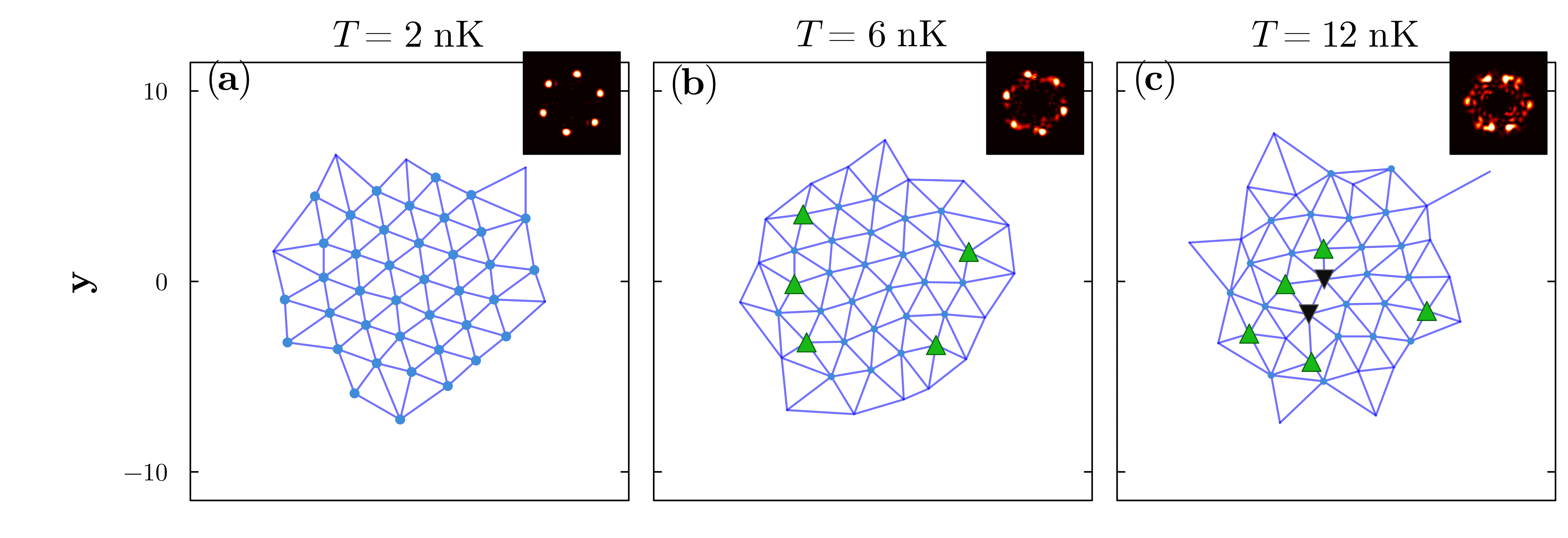}
    \vspace{-1.0cm} 
    \includegraphics[trim={5cm 0cm 0cm 4cm}, clip, width=1.05\columnwidth]{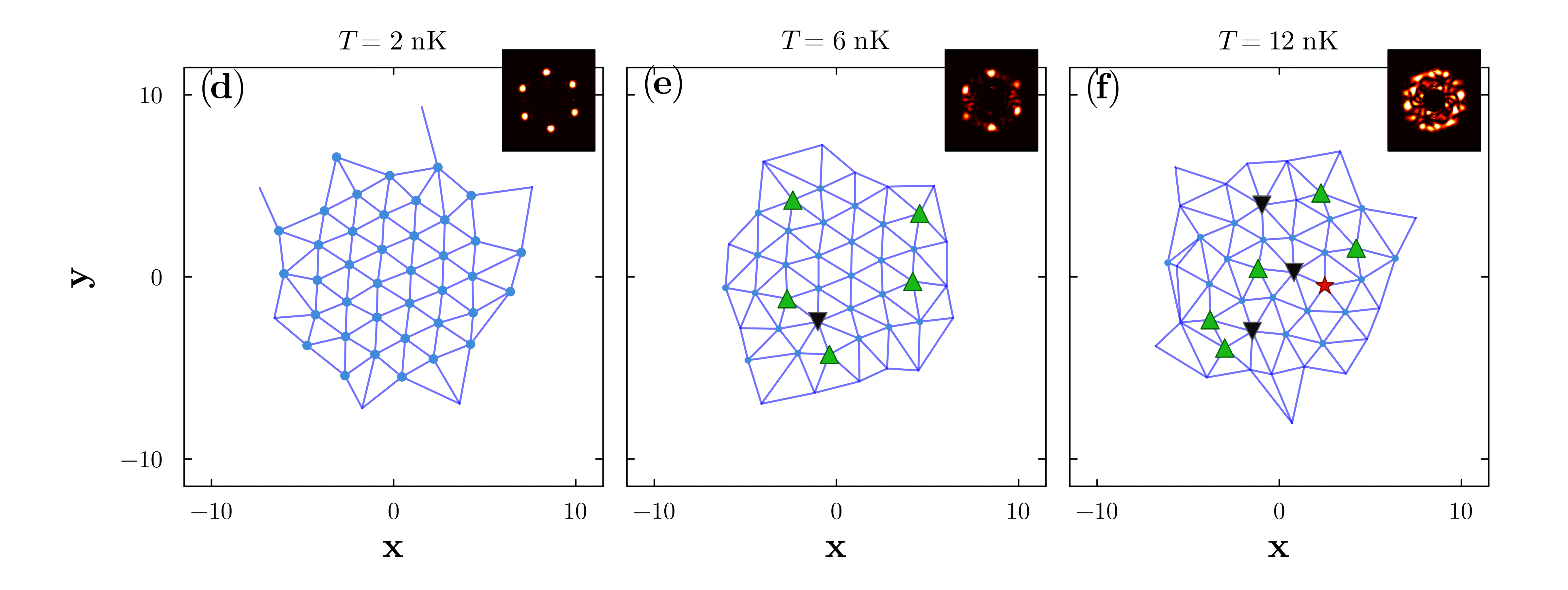}
    \vspace{0.4cm} 
    \caption{(Color online) \textbf{Topological Defect Mapping (Reduced System Size).} Delaunay triangulations of the vortex cores for the clean (top) and disordered (bottom) systems.}
    \label{fig:supp_triangulation}
\end{figure}

\begin{figure}[h!]
    \centering
    \includegraphics[trim={2cm 2cm 0cm 2cm}, clip, width=\columnwidth]{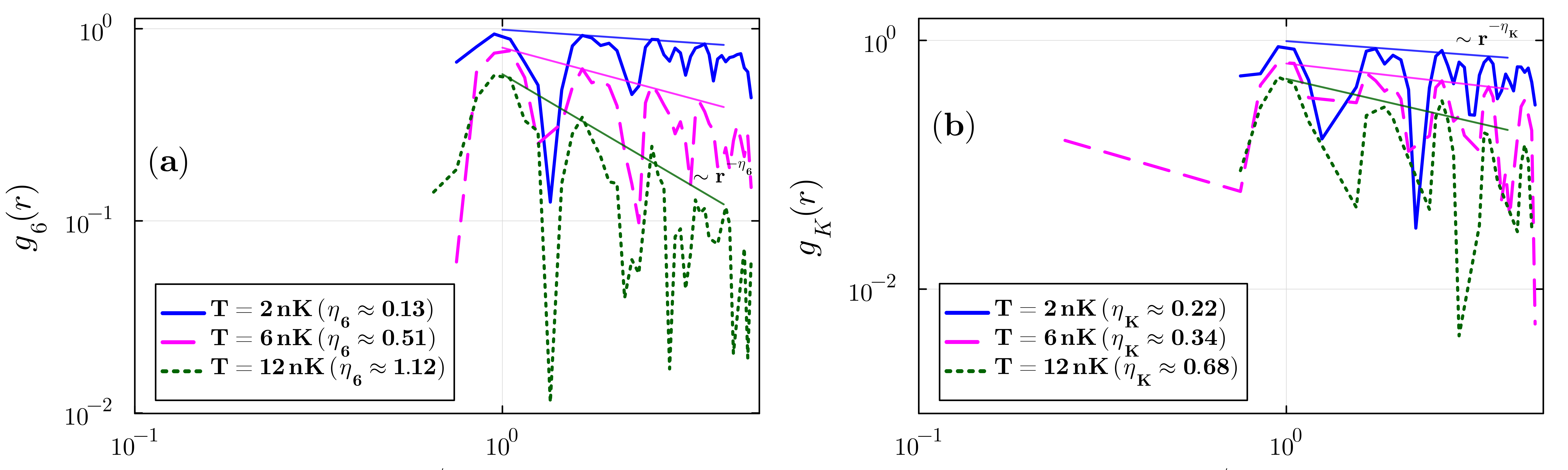}
    \vspace{-1.0cm} 
    \includegraphics[trim={2cm 0cm 0cm 2cm}, clip, width=\columnwidth]{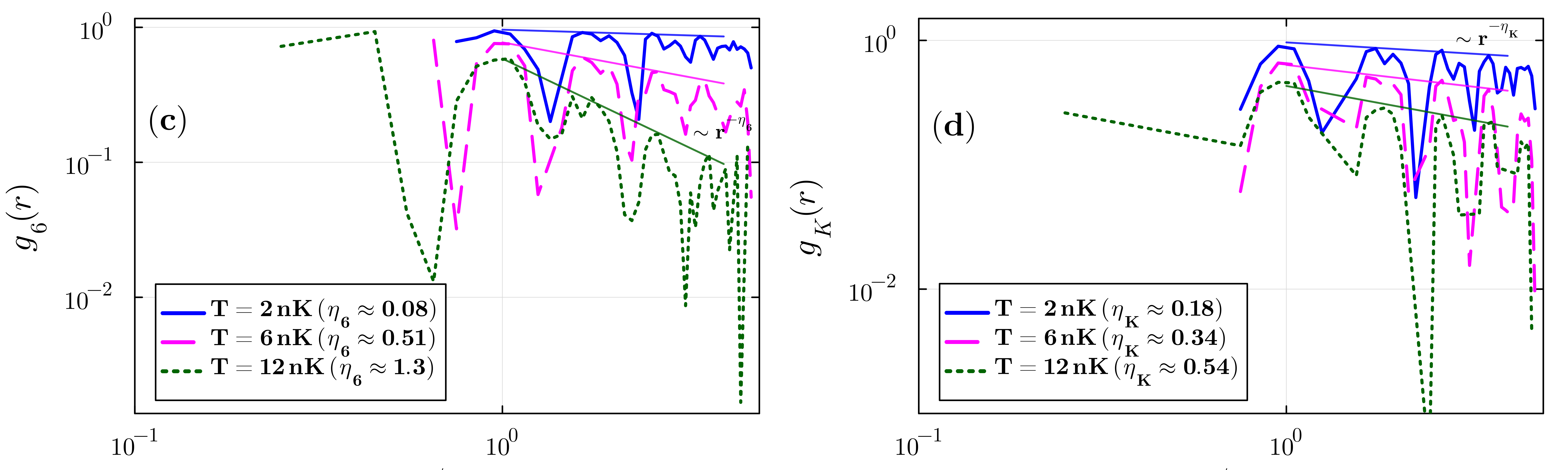}
    \vspace{0.4cm}
    \caption{\textbf{Correlation Functions (Reduced System Size).} Ensemble-averaged translational $g_K(r)$ and bond-orientational $g_6(r)$ correlation functions evaluated over 16 independent realizations.}
    \label{fig:supp_correlation}
\end{figure}

\begin{figure}[htbp!] 
    \centering
    
    \begin{overpic}[trim={0cm 0cm 0cm 1cm}, clip, width=\columnwidth]{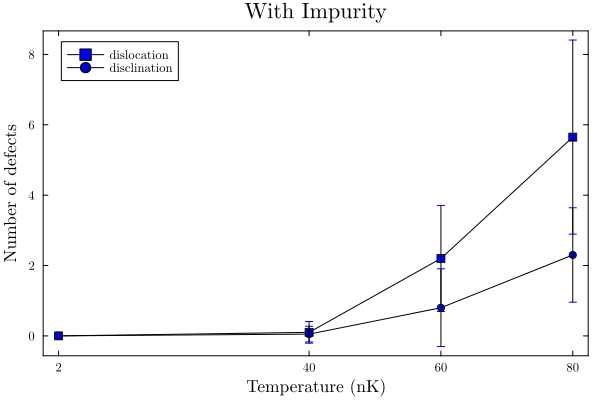}
        \put(35, 50){\textbf{Without Impurity}}
    \end{overpic}
    
    \vspace{0.4cm} 
    
    \begin{overpic}[trim={0cm 0cm 0cm 1cm}, clip, width=\columnwidth]{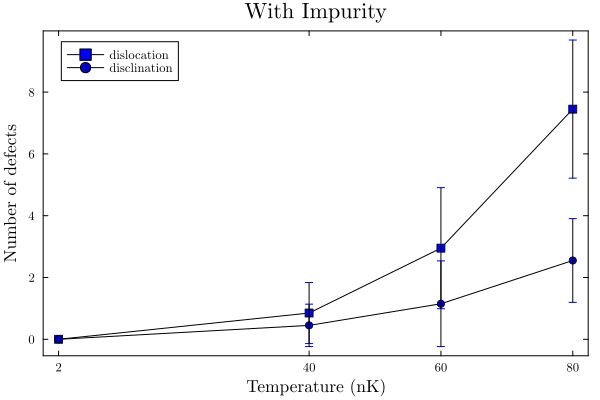}
        \put(35, 50){\textbf{With Impurity}}
    \end{overpic}
    
    \caption{Evolution of topological defects as a function of temperature. The thermally averaged number of dislocations (squares) and isolated disclinations (circles) is plotted against temperature. The top panel demonstrates defect proliferation in a pristine lattice (no impurity); the bottom panel illustrates the corresponding evolution in the presence of impurities.}
    \label{fig:defect_evolution}
\end{figure}

\textit{Finite Size Impact.}---To address the influence of finite-size artifacts and edge boundaries on vortex-lattice melting, we have performed additional simulations, on a reduced system size, as shown in Fig.~\ref{fig:supp_density}. The main text presents results for a larger system size; simulating a smaller vortex lattice provides a direct comparative baseline that helps us to disentangle intrinsic thermodynamic behaviors from finite-boundary effects. 

For this finite-size analysis, the parameters were scaled to yield a smaller crystalline domain. To ensure statistical robustness, despite the reduced spatial extent, we ensemble-averaged the results over 16 independent stochastic seed realizations for both the pristine (no impurity) and disordered (with impurity) systems across the temperature range studied.

As we demonstrate in Fig.~\ref{fig:supp_triangulation}, despite the increased prominence of boundaries in the small sizes, our results 
are qualitatively the same as in Fig.~\ref{fig:vortex_triangulation_comparison}. The spatial density profiles and Delaunay triangulations reveal the same impurity-mediated catalysis of topological defects where bound dislocations sequentially unbind into free disclinations. Furthermore, the correlation functions $g_6(r)$ and $g_K(r)$ continue to capture the characteristic algebraic decay signatures of two-step melting as seen in Fig.~\ref{fig:supp_correlation}. This confirms that two-step melting and the accelerating role of the impurity landscape reported in the main text are fundamental features of the system, rather than artifacts of a specific lattice size.
\newpage
\clearpage
\onecolumngrid
\appendix
\clearpage
\onecolumngrid
\appendix

\setcounter{equation}{0}
\setcounter{figure}{0}
\setcounter{table}{0}
\renewcommand{\theequation}{S\arabic{equation}}
\renewcommand{\thefigure}{S\arabic{figure}}
\renewcommand{\thetable}{S\arabic{table}}
\renewcommand{\theHequation}{S\arabic{equation}}
\renewcommand{\theHfigure}{S\arabic{figure}}
\renewcommand{\theHtable}{S\arabic{table}}

\section*{---Supplementary Material---\\ Two-Step Thermal Melting of a Vortex Lattice Mediated by Impurity in a Bose-Einstein Condensate}

\begin{center}
    Dipasha Chokeda,$^{1}$ Rahul Pandit,$^{2}$ and Mithun Thudiyangal$^{1}$\\[0.2em]
    \vspace{0.25cm}
    \textit{$^{1}$Center for Quantum Technologies and Complex Systems, Christ University, Bangalore, Karnataka-560029, India}\\
    \textit{$^{2}$Department of Physics, Indian Institute of Science, Bangalore 560012, India}\\
\end{center}
\label{Supplemental}

\subsection{1. Theoretical Model and the SPGPE}
We model a quasi-two-dimensional Bose-Einstein condensate (BEC) of atomic mass $m$, confined in a harmonic trapping potential with radial frequency $\omega_r$ and axial frequency $\omega_z$. The trap is rotated around the $z$-axis at a dimensional angular frequency $\Omega_{\mathrm{dim}}$. 

To capture the thermal fluctuations that drive the melting process, the time evolution of the macroscopic field $\Psi(\mathbf{r}, t)$ is governed by the continuous, dimensional Stochastic Projected Gross-Pitaevskii Equation (SPGPE):
\begin{equation}
    d\Psi = \mathcal{P} \left\{ -\frac{i}{\hbar} \mathcal{L}_{\mathrm{GP}}^{\mathrm{dim}} \Psi \, dt + \frac{\gamma}{\hbar} (\mu_{\mathrm{dim}} - \mathcal{L}_{\mathrm{GP}}^{\mathrm{dim}}) \Psi \, dt + dW_{\mathrm{dim}} \right\}\,,
    \label{eq:spgpe_dim}
\end{equation}
where $\hbar$ is the reduced Planck constant, $\gamma$ is the dimensionless dissipation rate accounting for energy exchange with the thermal reservoir, and $\mu_{\mathrm{dim}}$ is the dimensional chemical potential. The operator $\mathcal{P}$ is a projection operator that restricts the dynamics strictly to the highly occupied, low-energy coherent region $\mathbf{C}$, truncating high-energy thermal scattering. The full dimensional Gross-Pitaevskii operator is defined as:
\begin{equation}
    \mathcal{L}_{\mathrm{GP}}^{\mathrm{dim}} = -\frac{\hbar^2}{2m}\nabla^2 + \frac{1}{2}m\omega_r^2 r^2 - \Omega_{\mathrm{dim}} \hat{L}_z + g_{\mathrm{2D}}|\Psi|^2 + V_{\mathrm{imp}}^{\mathrm{dim}}(\mathbf{r}, t)\,,
\end{equation}
where $\hat{L}_z$ is the $z$-component of the angular momentum operator, $V_{\mathrm{imp}}^{\mathrm{dim}}$ is the impurity potential, and $g_{\mathrm{2D}} = 4\pi \hbar^2 a_s / (m \sqrt{2\pi} l_z)$ is the effective two-dimensional interaction parameter governed by the $s$-wave scattering length $a_s$ and the axial harmonic oscillator length $l_z = \sqrt{\hbar / m\omega_z}$. The complex Gaussian white noise $dW_{\mathrm{dim}}(\mathbf{r}, t)$ obeys the fluctuation-dissipation relation $\langle dW_{\mathrm{dim}}^*(\mathbf{r}, t) dW_{\mathrm{dim}}(\mathbf{r}', t) \rangle = (2\gamma k_B T / \hbar) \delta(\mathbf{r} - \mathbf{r}') dt$, explicitly linking the stochastic perturbations to the macroscopic reservoir temperature $T$ and the Boltzmann constant $k_B$.

For numerical simulation, we cast the SPGPE into a dimensionless form by scaling energies by $\hbar\omega_r$, time by $\omega_r^{-1}$, and spatial coordinates by the radial oscillator length $l_r = \sqrt{\hbar / m\omega_r}$. The dimensionless wavefunction is $\psi = \Psi l_r$. This yields the dimensionless SPGPE:
\begin{equation}
    d\psi = \mathcal{P} \Big\{ -i \mathcal{L}_{\mathrm{GP}} \psi \, dt + \gamma (\mu - \mathcal{L}_{\mathrm{GP}}) \psi \, dt + dW \Big\}\,,
    \label{eq:spgpe_dimensionless}
\end{equation}
with the dimensionless operator $\mathcal{L}_{\mathrm{GP}} = H_0 + V_{\mathrm{imp}} + u_{\mathrm{2D}}|\psi|^2$. Here, $H_0 = -\frac{1}{2}\nabla^2 + \frac{1}{2}r^2 - \Omega \hat{L}_z$ is the bare linear Hamiltonian, $\Omega = \Omega_{\mathrm{dim}} / \omega_r$ is the dimensionless rotation, $\mu = \mu_{\mathrm{dim}} / \hbar\omega_r$, and $u_{\mathrm{2D}} = m g_{\mathrm{2D}} / \hbar^2$. The dimensionless noise $dW$ satisfies $\langle dW^*(\mathbf{r}, t) dW(\mathbf{r}', t) \rangle =2 \gamma \tilde{T} \delta(\mathbf{r} - \mathbf{r}') dt$, where $\tilde{T} = k_B T / \hbar\omega_r$. 

We solve this model for varying temperatures ranging from $2\text{ nK}$ to $80\text{ nK}$. To eliminate stochastic noise and extract true thermodynamic properties, all physical observables are calculated as an ensemble average over 40 independent random noise seeds for each temperature. 

\subsection{2. Numerical Implementation}
To integrate the SPGPE numerically, the projection operator $\mathcal{P}$ is explicitly realized by expanding the condensate wave function $\psi(\mathbf{r}, t)$ in the basis of the single-particle eigenstates of the two-dimensional harmonic oscillator, $\phi_{nl}(r, \theta)$, where $n$ and $l$ represent the radial and angular quantum numbers, respectively. The coherent region $\mathbf{C}$ is strictly defined by imposing a dimensionless energy cutoff condition, safely chosen as $E_{\mathrm{cut}} = 5.0\hbar\omega_r$. This threshold securely isolates the macroscopic, low-energy vortex dynamics from the truncated high-energy thermal reservoir.

The evaluation of the nonlinear contact interaction term $u_{\mathrm{2D}}|\psi|^2\psi$ and the spatially varying impurity potential $V_{\mathrm{imp}}$ is computationally prohibitive if performed purely in the spectral domain because of complex mode-coupling convolutions. To circumvent this, we implement a mixed-quadrature pseudo-spectral Galerkin method, transforming the field between the spectral domain and the real-space grid at each time step. The continuous spatial integrals governing the mode projections are evaluated precisely using discrete quadrature rules. Specifically, the angular coordinate $\theta$ is discretized uniformly, enabling the rapid evaluation of angular momentum integrals via Fast Fourier Transforms (FFTs). The radial coordinate $r$ integration utilizes Gauss-Laguerre quadrature, which serves as the natural continuous measure for the harmonic oscillator eigenfunctions and yields exact polynomial integration up to the truncation limit.

The continuous stochastic time evolution is integrated using the Euler-Maruyama stepping scheme. For a discrete time step $\Delta t$, the time evolution of the condensate field takes the difference form:
\begin{equation}
    \psi(t + \Delta t) = \psi(t) + \mathcal{P} \Big\{ \big[ -i \mathcal{L}_{\mathrm{GP}} + \gamma (\mu - \mathcal{L}_{\mathrm{GP}}) \big] \psi(t) \Delta t + \Delta W \Big\}.
    \label{eq:euler_maruyama}
\end{equation}
The stochastic Wiener increment $\Delta W$ is constructed directly within the projected basis by generating independent complex Gaussian random variables for each available spectral mode. To assure that the fluctuation-dissipation theorem remains locally satisfied across the discrete step, the variance of the generated noise is explicitly scaled such that $\langle \Delta W^*(\mathbf{r}, t) \Delta W(\mathbf{r}', t) \rangle = 2\gamma \tilde{T} \delta(\mathbf{r} - \mathbf{r}') \Delta t$. This numerical architecture accurately preserves the delicate interplay between unitary Gross-Pitaevskii evolution, dissipative thermalization, and the microscopic fluctuations responsible for vortex lattice melting.

\subsection{3. Spectral Basis and the Linear Hamiltonian}
The simulation of the quasi-two-dimensional BEC is performed by expanding the dimensionless classical field $\psi(\mathbf{r}, t)$ into the analytical eigenstates of the 2D quantum harmonic oscillator. This spectral expansion perfectly captures the infinite-order spatial derivatives and the Coriolis rotation term without grid-based finite-difference errors. The macroscopic wavefunction is expanded as:
\begin{equation}
    \psi(r,\theta,t) = \sum_{k \in \mathbf{C}} c_k(t) \phi_k(r,\theta)\,,
\end{equation}
where $c_k(t)$ are the complex, time-dependent mode amplitudes and $\phi_k(r,\theta)$ are the Gauss-Laguerre basis functions. Each mode $k$ is uniquely identified by the radial quantum number $n$ and the azimuthal quantum number $l$. 

Because our defect landscape $V_{\mathrm{imp}}(\mathbf{r})$ is static, it acts as an external potential term. Consequently, the basis is determined strictly by the bare linear Hamiltonian $H_0 = -\frac{1}{2}\nabla^2 + \frac{1}{2}r^2 - \Omega \hat{L}_z$. Operating in this bare basis, $H_0$ is natively diagonal, yielding the exact analytical dimensionless single-particle energies:
\begin{equation}
    E_k \equiv E_{n,l} = 2n + |l| - \Omega l + 1\,,
\end{equation}
where $n$ is the radial quantum number and $l$ is the azimuthal quantum number. The projection operator $\mathcal{P}$ restricts the basis to the low-energy classical region $\mathbf{C}$ by explicitly truncating all modes where $E_k > E_{\mathrm{cut}}$, with our cutoff chosen as $E_{\mathrm{cut}} = 5.0 \hbar\omega_r $. 

\subsection{4. Projected SPGPE Integration}
By projecting the dimensionless continuous SPGPE onto our unperturbed eigenbasis $\phi_k$, we obtain a set of decoupled stochastic differential equations governing the individual mode amplitudes $c_k$:
\begin{equation}
    dc_k = -i \left( E_k c_k + F_k \right) dt + \gamma \left[ (\mu - E_k) c_k - F_k \right] dt + dW_k\,,
\end{equation}
where $E_k$ is the exact dimensionless single-particle energy of the bare linear Hamiltonian for mode $k$, and $dW_k$ is the projected complex noise for that specific mode. The term $F_k$ encapsulates the total nonlinear forcing including both the mean-field atomic interactions and the static, TF-weighted impurity landscape and is evaluated pseudo-spectrally at each time step:
\begin{equation}
    F_k = \int_{0}^{\infty} \int_{0}^{2\pi} \phi_k^*(r,\theta) \mathcal{P} \Big\{ \left(u_{\mathrm{2D}}|\psi|^2 + V_{\mathrm{imp}}(\mathbf{r}) \right) \psi \Big\} r \, dr \, d\theta\,.
\end{equation}
To evaluate $F_k$, the spectral amplitudes are transformed to a spatial grid, the nonlinear terms are computed locally, and the results are projected back to mode space. Azimuthally, this is achieved using a Fast Fourier Transform on a uniform grid of $N_\theta = 1024$ points. Radially, the grid is defined by the roots of the Laguerre polynomial $L_{N_r}(x)$, utilizing exact Gauss-Laguerre quadrature with $N_r = 60$. The radial grid points $r_i = \sqrt{x_i}$ automatically span from the trap center to an effective boundary of $r_{\mathrm{max}} \approx 15.5 \, l_r$. 

Computationally, the total impurity landscape is pre-calculated prior to the time evolution as a single, static 2D matrix on the pseudo-spectral grid. For our grid dimensions ($N_r \times N_\theta$), we construct the static weighted disorder matrix:
\begin{equation}
    M_{\mathrm{weighted}}(r_i, \theta_m) = \mathcal{W}_{\mathrm{TF}}(r_i) \sum_{j=1}^{N_{\mathrm{imp}}} \exp\left(-\frac{|\mathbf{r}_{i,m} - \mathbf{r}_j|^2}{2\sigma_{\mathrm{imp}}^2}\right)\,,
\end{equation}
where $\mathbf{r}_{i,m}$ are the discrete coordinates of the Gauss-Laguerre and Fourier grid points. During numerical time integration, this matrix is simply multiplied by the peak strength $V_0$ and the local field $\psi$. This allows for a significant reduction in computational overhead, as the spatial geometry and density weighting of the random defects remain fixed for all time steps. The resulting system is integrated using the Euler-Maruyama algorithm with a discrete time step of $\Delta t = 2 \times 10^{-4}$.

\begin{table}[htbp]
    \centering
    \caption{Parameters used for the Stochastic Projected Gross-Pitaevskii Equation (SPGPE) simulations.}
    \label{tab:simulation_parameters}
    \renewcommand{\arraystretch}{1.3} 
    \begin{tabular}{l c c}
        \hline\hline
        \textbf{Parameter} & \textbf{Symbol} & \textbf{Value / Unit} \\
        \hline
        \multicolumn{3}{c}{\textit{Physical \& Condensate Parameters}} \\
        \hline
        Mass of Rubidium-87 & $m_{\mathrm{Rb}}$ & $1.44316 \times 10^{-25} \text{ kg}$ \\
        Radial trap frequency & $\omega_r$ & $2\pi \times 8.3 \text{ Hz}$ \\
        Axial trap frequency & $\omega_z$ & $2\pi \times 5.3 \text{ Hz}$ \\
        Trap aspect ratio & $\lambda_z = \omega_z/\omega_r$ & $5.3/8.3 \approx 0.638$ \\
        s-wave scattering length & $a_s$ & $5.31 \text{ nm}$ \\
        Dissipation factor & $\gamma$ & $0.01$ \\
        Zero-point energy floor & $\epsilon_0$ & $1.0 + 0.5(\omega_z/\omega_r) \approx 1.319 \, \hbar\omega_r$ \\
        \hline
        \multicolumn{3}{c}{\textit{Numerical \& Grid Parameters}} \\
        \hline
        Spatial resolution & $N_{res}$ & $1024 \times 1024$ \\
        Spatial step size & $\delta x, \delta y$ & $36.0 / 1023 \approx 0.035 \, a_0$ \\
        Time step & $\delta t$ & $2 \times 10^{-4} \, \omega_r^{-1}$ \\
        Simulation domain & $L_x \times L_y$ & $[-18.0, 18.0] \times [-18.0, 18.0] \, a_0$ \\
        Energy cutoff & $E_c$ & $5.0 \, \hbar\omega_r$ \\
        Initial chemical potential & $\mu_i$ & $0.5 \, \epsilon_0$ \\
        Final chemical potential & $\mu_f$ & $3.5 \, \epsilon_0$ \\
        \hline
        \multicolumn{3}{c}{\textit{Rotation \& Impurity Parameters}} \\
        \hline
        Rotational frequency & $\Omega$ & $0.979 \, \omega_r$ \\
        Number of impurities & $N_{\mathrm{imp}}$ & $80$ \\
        Impurity strength & $V_0$ & $3.0 \, \hbar\omega_r$ \\
        Impurity width & $\sigma_{\mathrm{imp}}$ & $0.8 \, a_0$ \\
        \hline\hline
    \end{tabular}
\end{table}

\begin{figure*}[htbp!] 
    \centering 
    \includegraphics[trim={0cm 15cm 0cm 0cm}, clip, width=\textwidth]{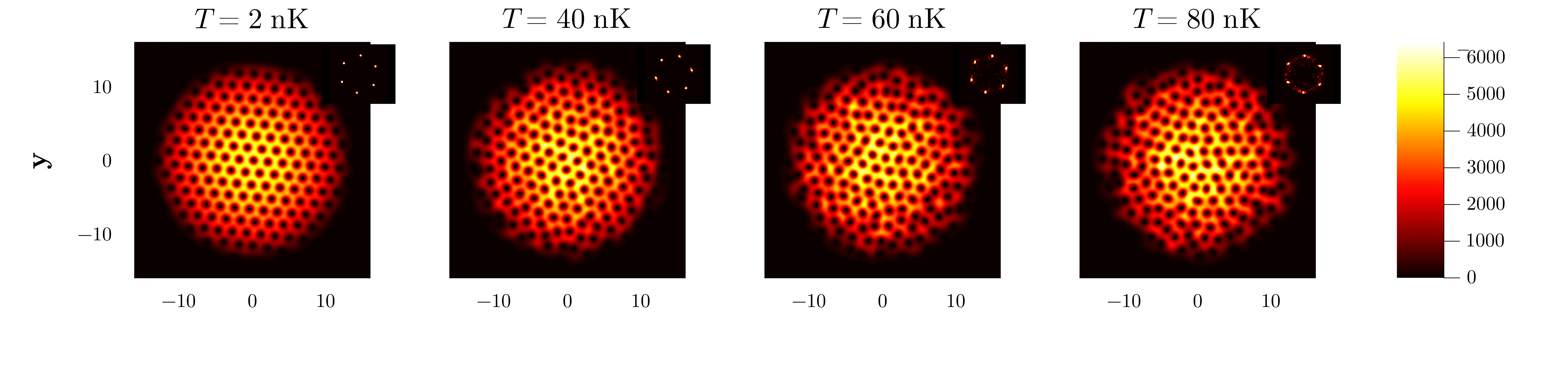}
    \vspace{-0.5cm}
    \includegraphics[trim={0cm 0cm 0cm 0cm}, clip, width=\textwidth]{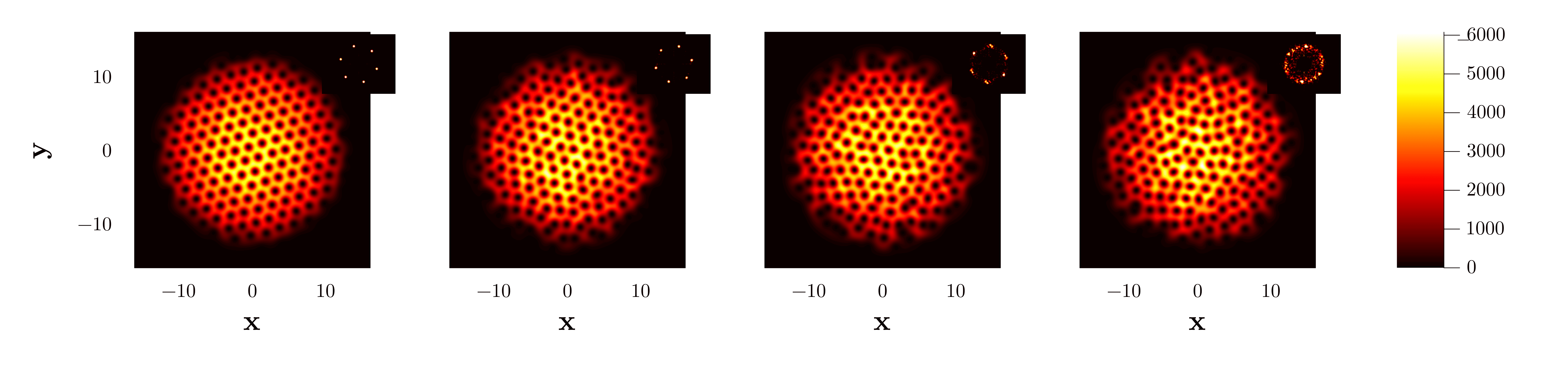}
    \vspace{-0.8cm}
    \caption{(Color online) In-situ density profiles $|\psi(x,y)|^2$ obtained from SPGPE simulations for increasing temperatures, comparing a pristine system (top row) with a disordered system (bottom row). The disordered structures in the bottom row are formed using a density-dependent impurity potential comprising $N_{\mathrm{imp}} = 80$ impurities with a strength of $V_0 = 3\hbar\omega_r$. This potential causes pronounced melting and chaotic vortex phase mixing near the center, while structural integrity persists longer at the edges. The general parameters are $\mu_i = 0.5\epsilon_0$, $\mu_f = 3.5\epsilon_0$, $\Omega = 0.979$, $E_c = 5\hbar\omega_r$, and $\sigma_{\mathrm{imp}} = 0.8$, where $\epsilon_0 \approx 1.32 \hbar\omega_r$ is the zero-point energy of the harmonic trap. For a given disordered simulation case, the spatial configuration of the impurities is generated using a fixed random seed across all temperatures to maintain a consistent defect geometry.} 
    \label{fig:density_evolution1}
\end{figure*}

Fig.~\ref{fig:density_evolution1} shows the density profile obtained from SPGPE simulations for increasing temperatures, comparing a pristine system (top row) with a disordered system (bottom row). The marked vortex locations are shown in Fig.~1 of the main paper.

\section{5. Melting of the Vortex Lattice}
\label{sec:sequential_melting}

The melting of the two-dimensional vortex lattice is analyzed within the framework of the Berezinskii-Kosterlitz-Thouless-Halperin-Nelson-Young (BKTHNY) theory. Unlike typical three-dimensional crystals that melt via a single first-order transition, two-dimensional lattices melt via a sequential, two-step process mediated by the successive unbinding of topological defects~\cite{strandburg1988two}. 

\subsection{5.1 Defect Classification}
In a perfect triangular Abrikosov lattice, all bulk vortices exhibit 6-fold coordination ($z=6$). Thermal fluctuations give rise to topological defects, which we classify as follows:
\begin{itemize}
    \item \textbf{Dislocations:} Bound pairs of 5-fold and 7-fold coordinated vortices (5-7 pairs). The proliferation of these defects destroys quasi-long-range translational order but preserves orientational order. Although more complex coordination geometries may occasionally emerge, these 5-7 pairs are the primary drivers of the initial melting transition.
    \item \textbf{Disclinations:} Isolated 5-fold or 7-fold coordinated vortices. These arise from the thermal dissociation of dislocation pairs and completely destroy any remaining orientational order in the system.
\end{itemize}
\subsection{5.2 Spatial Correlation Functions}\label{subsec: Correlation_define}

To quantify the spatial coherence of the vortex lattice and distinguish between the solid, hexatic, and liquid phases, we compute the spatial translational correlation function $g_K(r)$ and the bond-orientational correlation function $g_6(r)$.

\subsubsection{1. Bond-Orientational Correlation Function $g_6(r)$}
The persistence of six-fold rotational symmetry across the vortex array is measured by the local bond-orientational correlation function $g_6(r)$, defined as:
\begin{equation}\label{eq: g6}
g_{6}(r) = \frac{\sum_{i,j} \Theta\left(\frac{\Delta r}{2} - \left|r - |\mathbf{r}_i - \mathbf{r}_j|\right|\right) \cos\left[6\left(\theta(\mathbf{r}_i) - \theta(\mathbf{r}_j)\right)\right]}{n(r,\Delta r)}\,,
\end{equation}
where $\theta(\mathbf{r}_i)$ denotes the orientation angle of the bond connecting the vortex at $\mathbf{r}_i$ to its nearest neighbors relative to a fixed reference axis. The function $\Theta(x)$ represents the Heaviside step function, which restricts the summation to pairs of bonds separated by a radial distance within a window of width $\Delta r$ centered at $r$. The radial normalization factor $n(r,\Delta r)$ counts the total number of bond pairs within this shell:
\begin{equation}
n(r,\Delta r) = \sum_{i,j} \Theta\left(\frac{\Delta r}{2} - \left|r - |\mathbf{r}_i - \mathbf{r}_j|\right|\right)\,.
\end{equation}
\subsubsection{2. Translational Correlation Function \texorpdfstring{$g_K(r)$}{gK(r)}}
The spatial decay of positional lattice order is evaluated via the translational correlation function $g_K(r)$, computed at the principal reciprocal lattice vector $\mathbf{K}$ of the pristine vortex array:
\begin{equation}\label{eq: gk}
g_{K}(r) = \frac{\sum_{i,j} \Theta\left(\frac{\Delta r}{2} - \left|r - |\mathbf{R}_i - \mathbf{R}_j|\right|\right) \cos\left[\mathbf{K} \cdot (\mathbf{R}_i - \mathbf{R}_j)\right]}{N(r,\Delta r)}\,,
\end{equation}
where $\mathbf{R}_i$ and $\mathbf{R}_j$ denote the spatial positions of the $i$-th and $j$-th vortex cores, respectively. The normalization term $N(r, \Delta r)$ represents the total number of vortex core pairs separated by a distance $r$ within the radial shell $\Delta r$:
\begin{equation}
N(r, \Delta r) = \sum_{i,j} \Theta\left(\frac{\Delta r}{2} - \left|r - |\mathbf{R}_i - \mathbf{R}_j|\right|\right).
\end{equation}

In the crystalline solid state, $g_K(r)$ exhibits algebraic (power-law) decay, whereas $g_6(r)$ approaches a non-zero constant value. In the intermediate hexatic phase, translational correlations decay exponentially, but orientational correlations exhibit the power-law decay $g_6(r) \sim r^{-\eta_6}$. Finally, in the isotropic liquid phase, both $g_K(r)$ and $g_6(r)$ decay exponentially with distance.

\subsection{5.3 Numerical Simulation of Sequential Melting}
\label{sec:appendix_simulation}
We perform a simulation of sequential melting of the vortex lattice by increasing the temperature without initializing an independent thermal state for each temperature.  Our method explicitly mimics a continuous heating process (a thermal quench sequence) to track the evolution of a single crystalline domain as it melts.

The defining feature of our numerical method is the sequential temperature quench. The protocol begins with a crystallization stage at $2\text{ nK}$, where the system is initially seeded with a thermalized state and allowed to evolve for $t = 950\,\omega_r^{-1}$. This prolonged equilibration allows the system to find its equilibrium, forming a highly ordered Abrikosov triangular lattice subject to the static impurity potential. Following this, sequential quenching is applied at $40\text{ nK}$, $60\text{ nK}$, and $80\text{ nK}$. Upon reaching equilibrium at $2\text{ nK}$, the final complex mode amplitudes are explicitly passed as the initial state for the subsequent temperature step. The thermal noise amplitude is abruptly increased to reflect the new target temperature, and the system is evolved again for $t = 950\,\omega_r^{-1}$.

\begin{figure*}[htpb]
    \centering
    \includegraphics[trim={0cm 10cm 0cm 1cm}, clip, width=\textwidth]{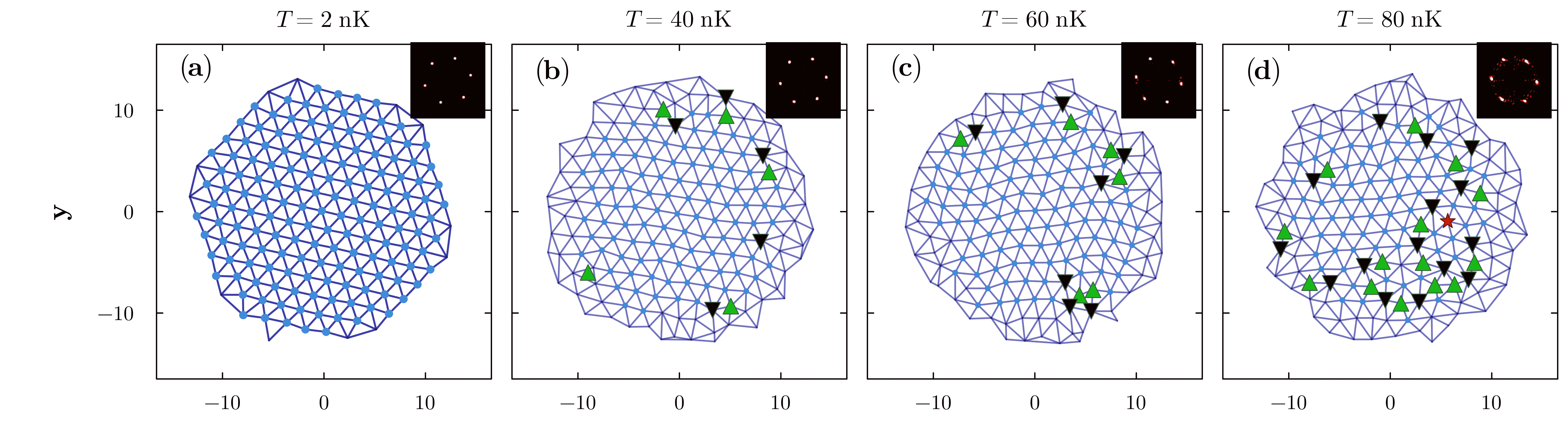}
    \vspace{-2cm}
    \includegraphics[trim={0.5cm 0cm 0cm 3cm}, clip, width=\textwidth]{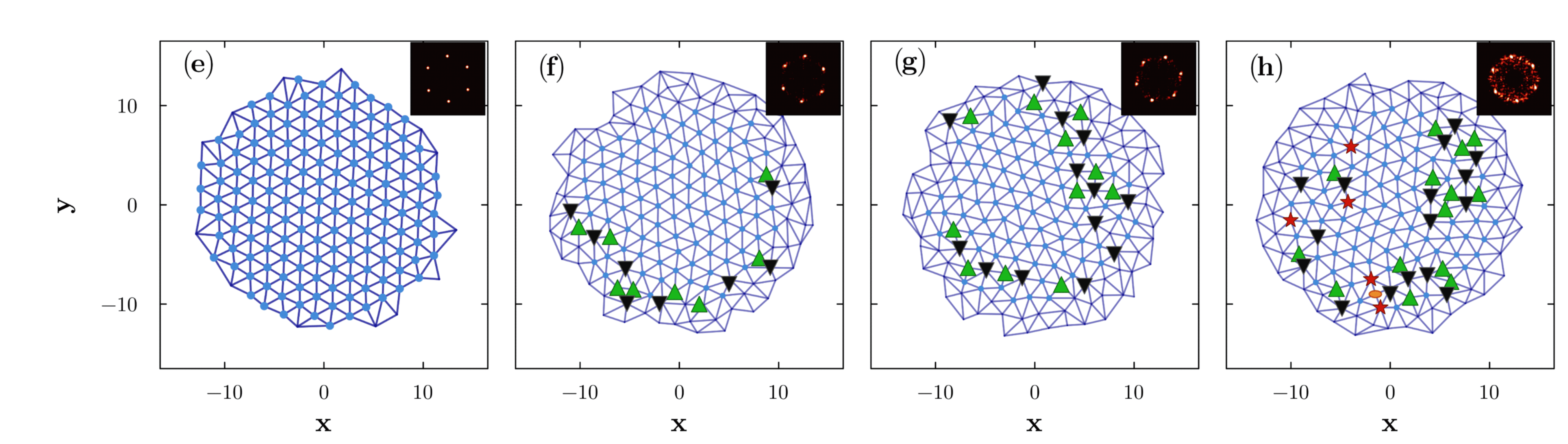}
    \vspace{1.2cm}\caption{(Color online) \textbf{Microscopic defect mapping and sequential melting of the vortex lattice.} Spatial distribution of vortex cores and their topological defects across the temperature sequence $T \in \{2, 40, 60, 80\}\text{ nK}$. The underlying lattice connectivity is determined via Delaunay triangulation (dark blue links). Bulk vortices with perfect 6-fold coordination ($z=6$) are marked by blue dots. As temperature increases, thermal fluctuations induce topological defects. \textbf{Dislocations} (bound 5-7 defect pairs) are indicated by green upward triangles ($z=5$) and black downward triangles ($z=7$). \textbf{Disclinations} (isolated, unbound defects) are indicated by red stars. \textbf{Insets:} The corresponding 2D static structure factor, $S(\mathbf{k})$, for each temperature. At $2\text{ nK}$ and $40\text{nK}$ (solid phase), $S(\mathbf{k})$ shows sharp Bragg peaks indicating long-range orientational and quasi-long-range translational order. At $60\text{ nK}$ (hexatic phase), the proliferation of dislocation pairs smears the peaks into distinct azimuthal arcs. At $80\text{ nK}$ (disordered lattice), the unbinding of pairs into isolated disclinations destroys all orientational order, yielding a continuous, disordered ring.}
    \label{fig:vortex_melting}
\end{figure*}

By utilizing the equilibrium state of temperature step $T_i$ as the initial condition for step $T_{i+1}$, we guarantee that the specific global orientation, grain boundaries, and pinned vortices of the crystal are preserved. This allows us to track the exact same crystal domain as thermal fluctuations independently induce the unbinding of 5-7 dislocation pairs (hexatic phase) and ultimately free disclinations (disordered phase), directly visualizing the BKTHNY melting mechanism without ensemble-averaging artifacts. 

Tracking the spatial distribution of these defects and the static structure factor $S(\mathbf{k})$ across our temperature range ($2\text{ nK}$ to $80\text{ nK}$) allows us to observe clearly the distinct stages of the BKTHNY melting sequence:

\subsubsection{Solid Phase ($T \approx 2\text{ nK}$)}
At ultra-low temperatures, the system is a highly ordered triangular lattice. The vast majority of bulk vortices are defect-free and 6-fold coordinated (blue dots). The corresponding structure factor exhibits sharp, distinct Bragg peaks with hexagonal symmetry, confirming the presence of both quasi-long-range translational and long-range orientational order.

\subsubsection{Hexatic Phase ($T \approx 40\text{ nK} - 60\text{ nK}$)}
As thermal fluctuations increase, dislocation pairs (adjacent $Z=5$ and $Z=7$ defects, denoted by green and black triangles, respectively) begin to proliferate. The unbinding of complex defect clusters into isolated dislocations drives the transition into the intermediate hexatic phase. Here, translational order decays exponentially (becoming short-range), but quasi-long-range orientational order persists. In the structure factor, this is observed as the characteristic broadening of the distinct Bragg peaks into azimuthally smeared arcs.

\subsubsection{Disordered Phase ($T \geq 80\text{ nK}$)}
At higher temperatures, the system undergoes the second phase transition. Thermal energy overcomes the energetic cost of unbinding the 5-7 dislocation pairs, causing them to dissociate into isolated, freely mobile disclinations (marked by red stars for $z=5$ and $z=7$, respectively). The proliferation of these free disclinations isotropizes the system, completely destroying all orientational order. The vortex spatial distribution becomes entirely liquid-like, and the structure factor degrades into a continuous, uniform ring characteristic of a disordered lattice.

\subsection{6. Influence of Uniform Disorder: The $\mathcal{W}_{\mathrm{TF}} = 1$ Case}
\label{sec:uniform_disorder_wtf1}

To elucidate the role of the spatial distribution of the disorder potential on vortex-lattice melting, we investigate an alternative configuration where the Thomas-Fermi density weighting is explicitly removed, setting $\mathcal{W}_{\mathrm{TF}}(\mathbf{r}) = 1$ uniformly across the entire spatial domain. This allows us to confirm an additional claim regarding the lattice's sensitivity to boundary effects and the relative scaling of the impurity barriers.

In this unweighted regime, the static impurity landscape $V_{\mathrm{imp}}(\mathbf{r})$ mimics a purely uniform optical speckle potential. Because the bare impurity strength $V_0$ is no longer scaled by the local atomic density, the effective energy barrier of the defects relative to the local chemical potential becomes disproportionately large in the low-density peripheral regions of the condensate. Rather than smoothly tapering off, the impurities near the Thomas-Fermi boundary act as severe, localized hard-wall obstacles.

\begin{figure*}[htbp!]
    \centering
    \includegraphics[trim={0cm 6cm 0cm 1cm}, clip, width=\textwidth]{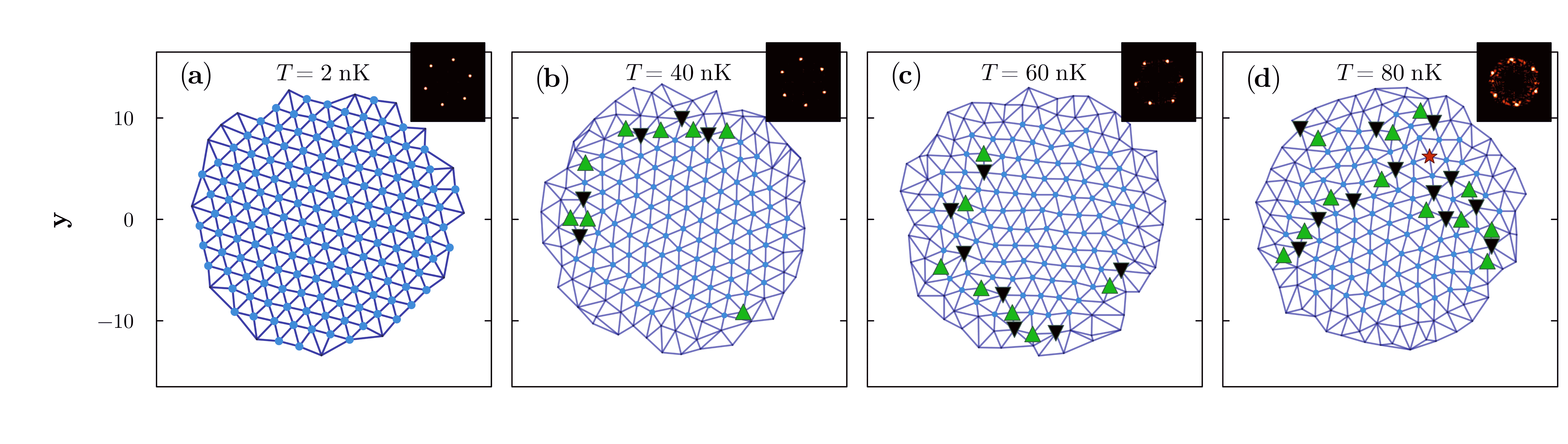}
    \vspace{-1.5cm} 
    \includegraphics[trim={0cm 0cm 0cm 6cm}, clip, width=\textwidth]{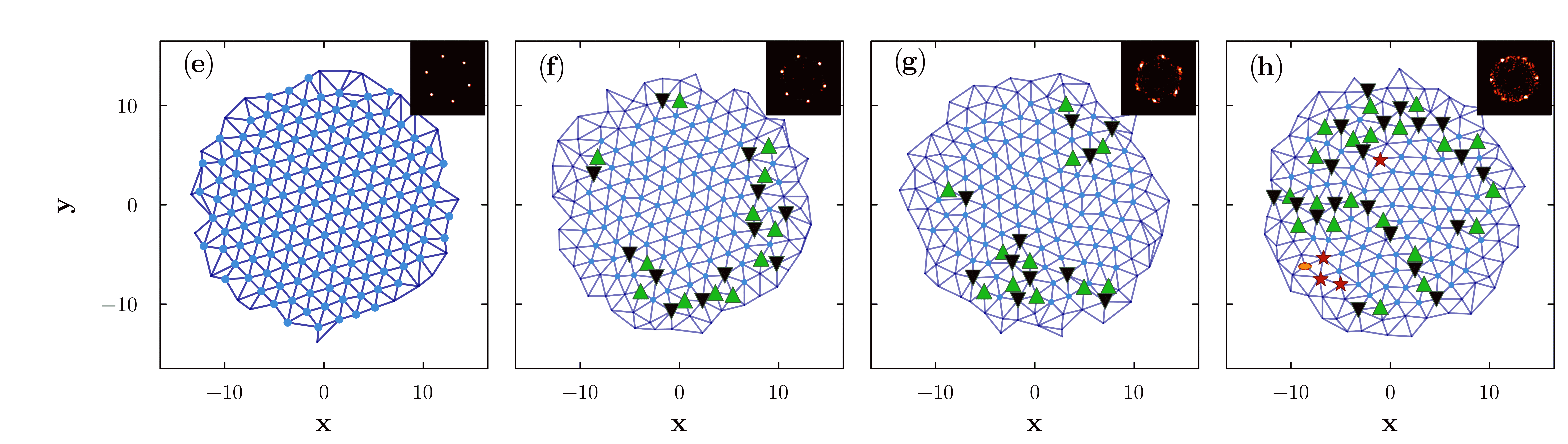}
    \vspace{0.8cm} 
    \caption{(Color online) Topological defect mapping of vortex lattices via Delaunay triangulation for $T = 2$--$80$ nK. Here, $z$ represents the coordination number and $N_{\mathrm{imp}}$ is the number of impurities. \textbf{(Top row)} Pristine system exhibiting thermal defect proliferation. \textbf{(Bottom row)} System with a random Gaussian impurity landscape utilizing a weighting factor of $\mathcal{W}_{TF} = 1$. This configuration shows a significant increase in the number of dislocations.}
    \label{fig:appendix_wtf_1_comparison}
\end{figure*}

As demonstrated in Fig.~\ref{fig:appendix_wtf_1_comparison} (bottom row), this uniform-disorder configuration fundamentally alters the baseline structural integrity of the vortex lattice. The strong peripheral pinning centers induce frustration near the condensate edge. This configuration shows a significant increase in the number of dislocations. 

\label{20runs}

Our primary paper presents the correlation data averaged over 40 independent stochastic noise realizations to ensure maximal statistical robustness; we provide the corresponding 20-run ensemble averages here for direct comparison. The spatial correlation metrics, specifically the translational correlation function $g_K(r)$ and the bond-orientational correlation function $g_6(r)$, have been evaluated in the same temperature regime of $2$~nK to $80$~nK.

These 20-run averages demonstrate the same structural crossover and two-step melting process observed in the larger ensemble:
\begin{itemize}
    \item At ultra-low temperatures ($T \approx 2$~nK), $g_6(r)$ maintains a flat profile, indicating the true long-range orientational order that is characteristic of a pristine solid crystal.
    \item As the temperature increases toward the intermediate regime ($60$~nK), $g_K(r)$ exhibits rapid exponential decay because of the proliferation of dislocations.
    \item In this same intermediate regime, $g_6(r)$ displays a slow algebraic decay, confirming quasi-long-range orientational order and verifying the presence of the hexatic phase.
    \item Finally, at $T = 80$~nK, both correlation functions decay exponentially as isolated disclinations unbind, marking the final transition into a fully disordered lattice.
\end{itemize}

\begin{figure}[htbp]
    \centering
    \includegraphics[width=0.4\linewidth]{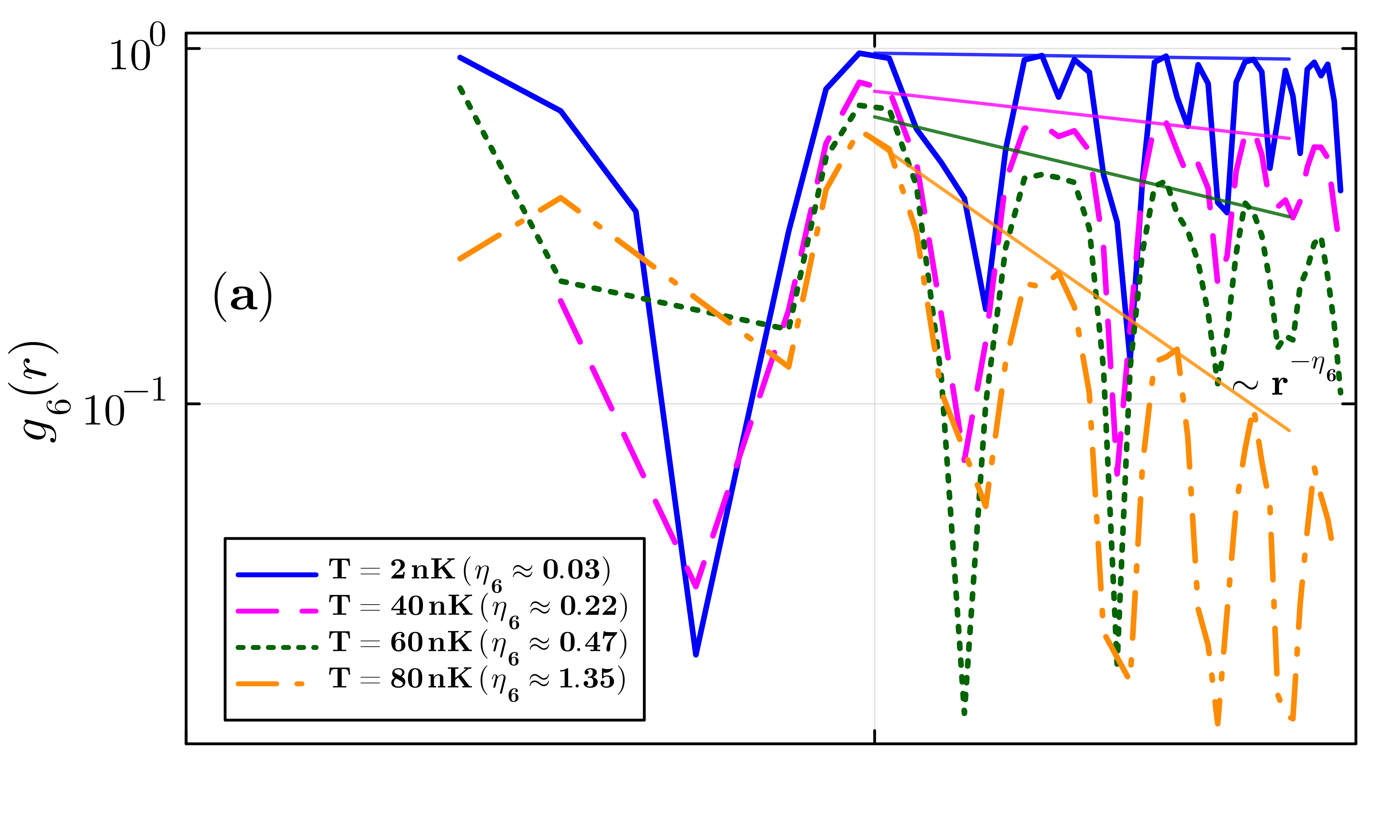}
    \vspace{-2cm}
     \includegraphics[width=0.4\linewidth]{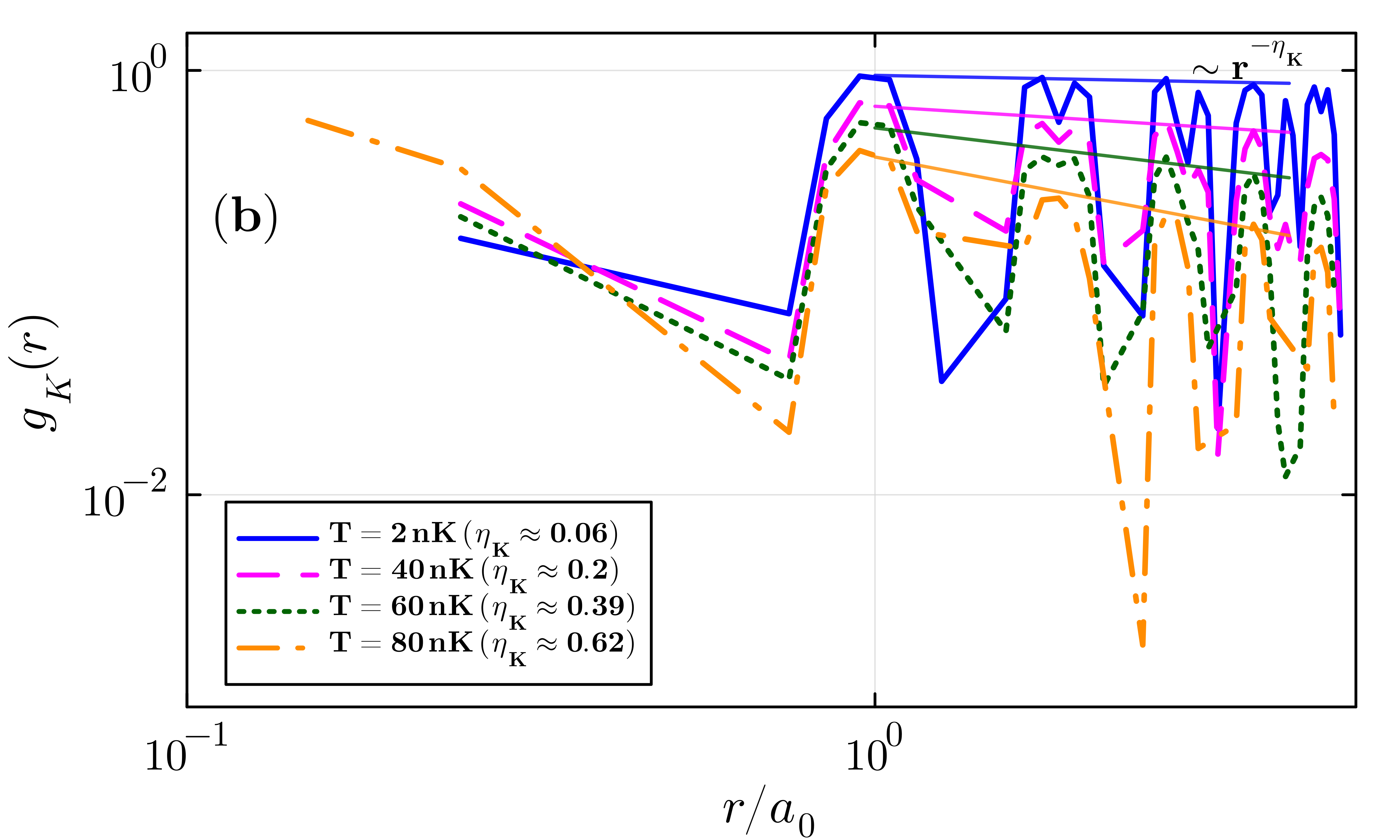}
     \vspace{1.5cm}
    \caption{Correlation functions averaged over a 20-run stochastic ensemble, plotted across a temperature regime of 2~nK to 80~nK for system with impurity.}
    \label{fig:20run_linear}
\end{figure}
\begin{figure*}[htpb]
    \centering
    \includegraphics[width=0.4\textwidth]{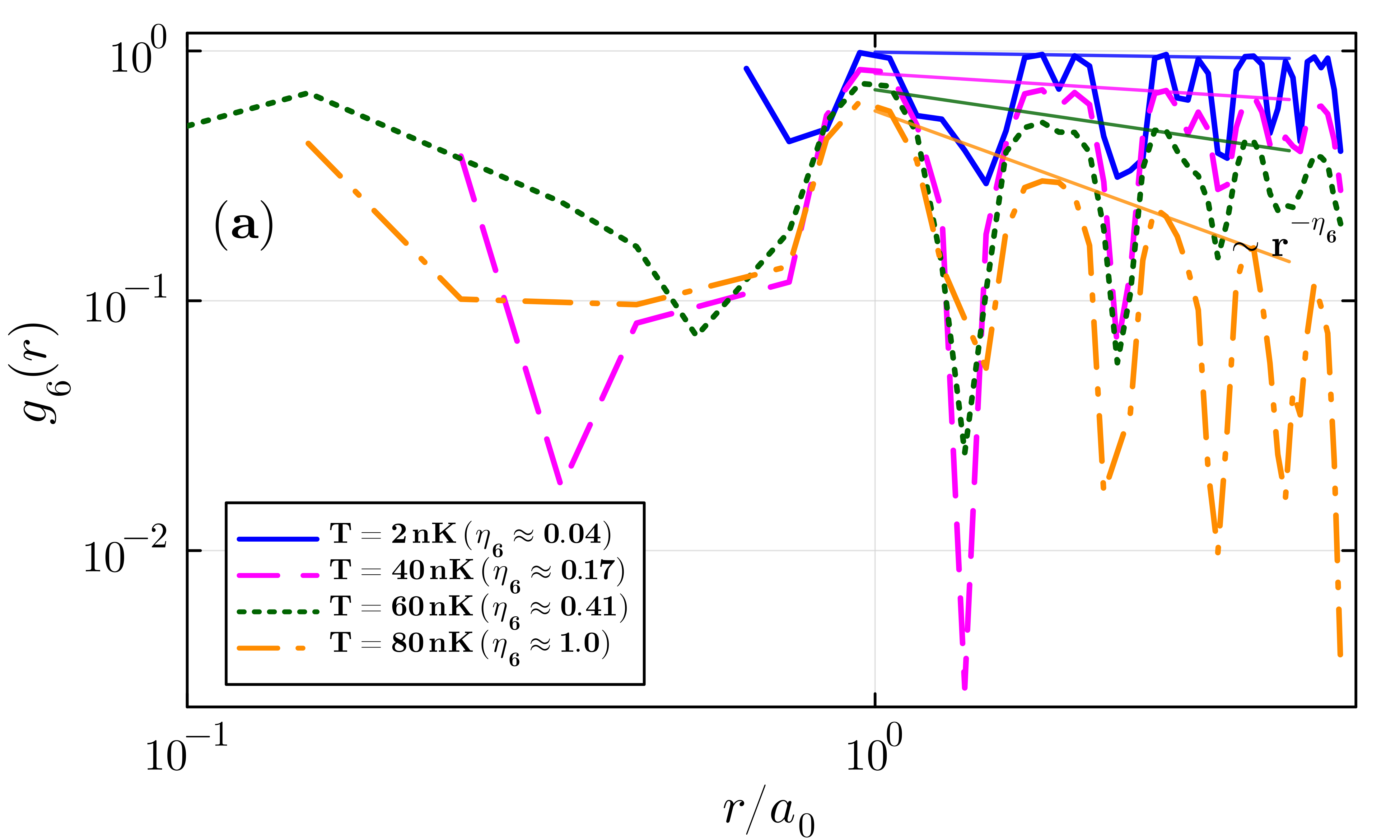}
    \vspace{-2cm}
    \includegraphics[width=0.4\textwidth]{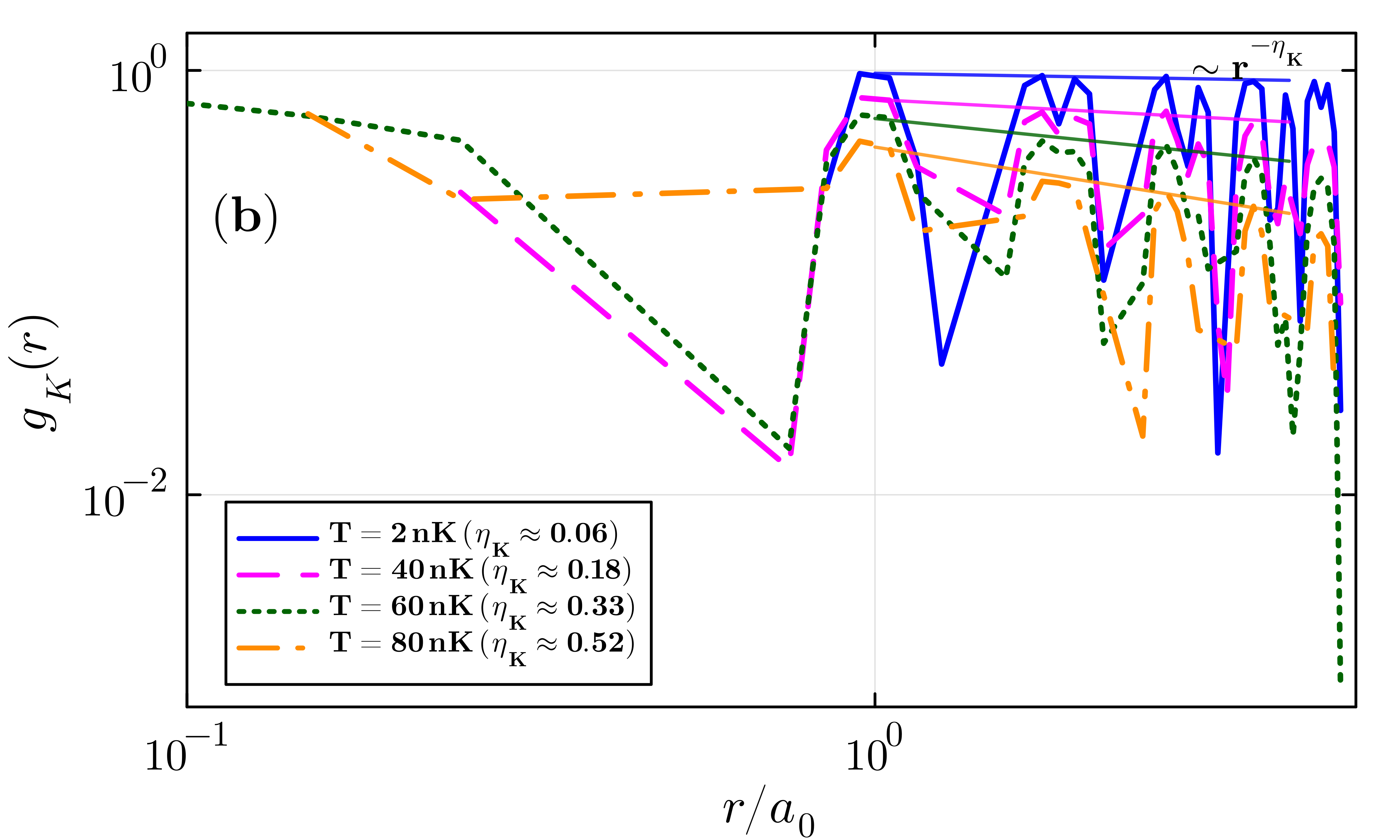}
    \vspace{1.5cm}
    \caption{Spatial correlation functions plotted on a log-log scale to highlight characteristic algebraic decay regimes in a pristine system averaged over 20 runs.}
    \label{fig:eta_no_imp}
\end{figure*}

\begin{figure}[h!]
    \centering
    \begin{tabular}{@{}c@{\hspace{2mm}}c@{}}
        \includegraphics[trim={1cm 0cm 1cm 0cm}, clip, width=0.49\textwidth]{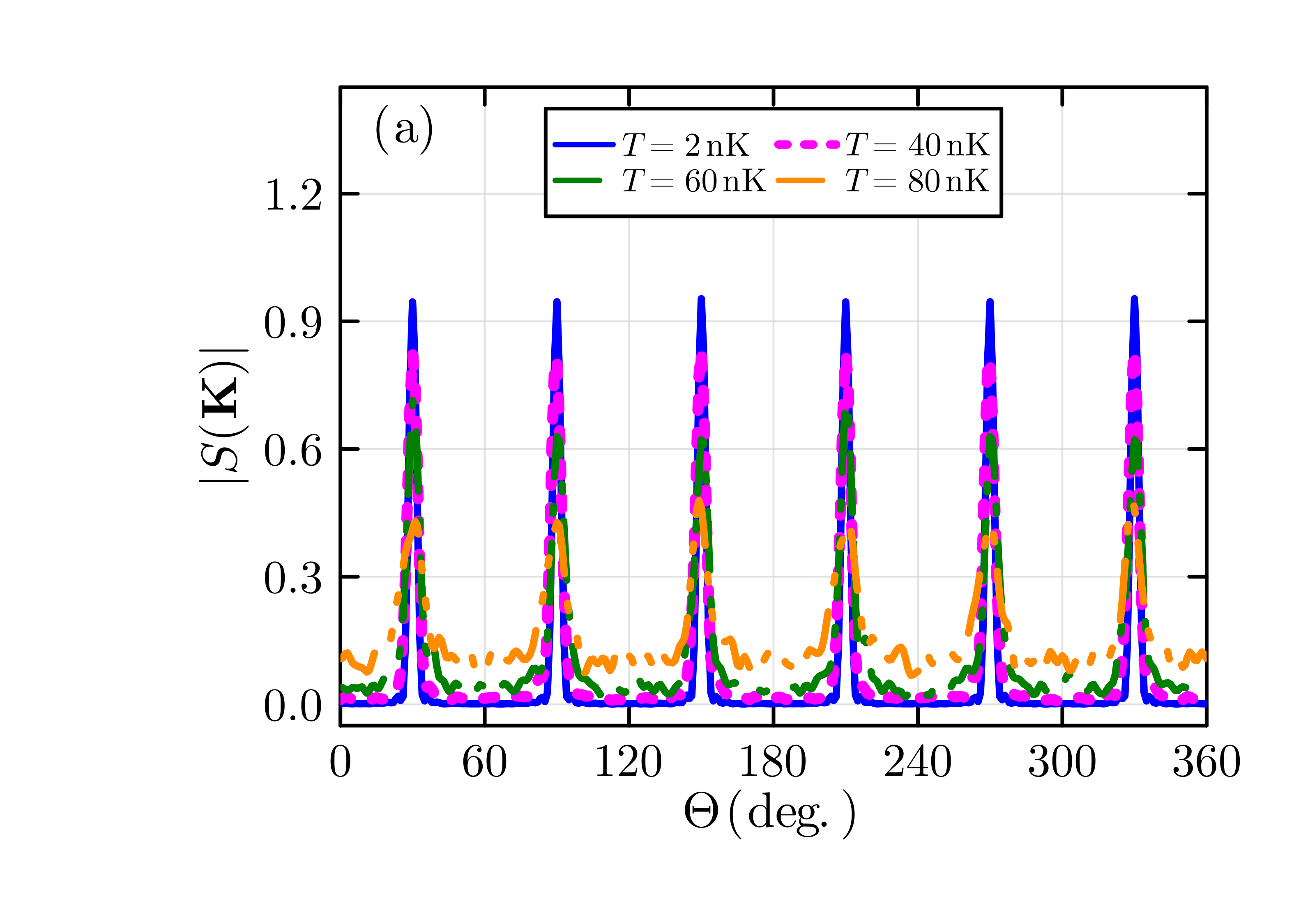} &
        \includegraphics[trim={1cm 0cm 1cm 0cm}, clip, width=0.49\textwidth]{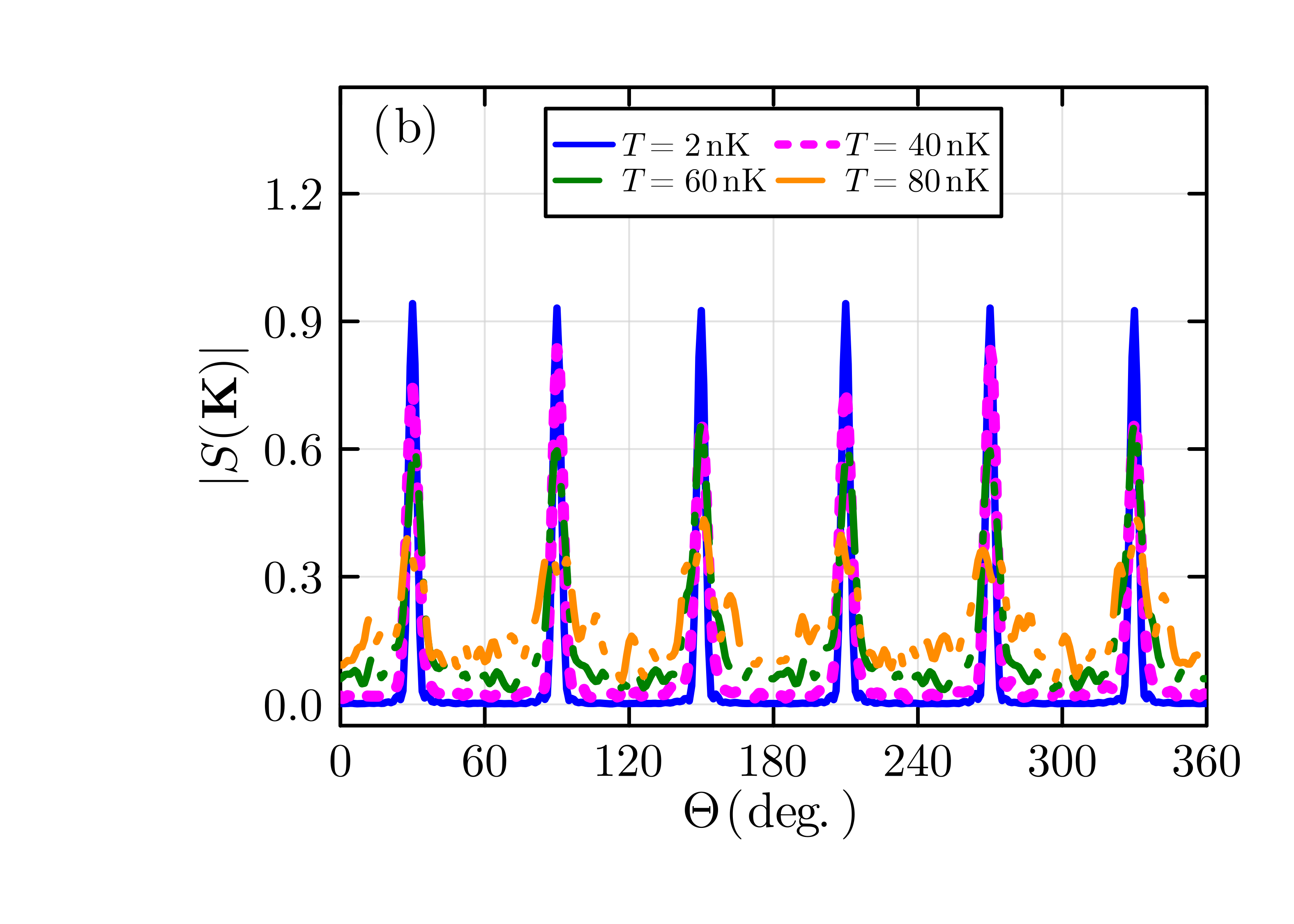}
    \end{tabular}
    \vspace{-0.8cm}
    \caption{Normalized azimuthal profile of the static structure factor intensity, $\lvert S(\mathbf{K})\rvert$, as a function of the azimuthal angle $\Theta$ for (a) the pristine system and (b) system subjected to impurity averaged over 20 runs.}
    \label{fig:sk}
\end{figure}
\subsection{Comparison with Continuum BKTHNY Melting Theory}
\label{Gifford2008}
To benchmark our finite-size Stochastic Projected Gross--Pitaevskii Equation (SPGPE) simulations against continuum elasticity theory, we evaluate the analytical BKTHNY melting relations derived by Gifford and Baym~\cite{gifford2008} using our parameters for $^{87}\mathrm{Rb}$ (namely, $\omega_r = 2\pi \times 8.3~\mathrm{Hz}$, $\omega_z = 2\pi \times 5.3~\mathrm{Hz}$, $a_s = 5.31~\mathrm{nm}$, $\Omega = 0.979\omega_r$, and $\mu_f = 3.5\epsilon_0$). In the incompressible Thomas--Fermi (TF) limit, combining the unrenormalized dislocation-unbinding criterion $k_B T_m^{(0)} = \mu_{\mathrm{shear}} a_0^2 / (4\pi)$ with the lattice shear stiffness $\mu_{\mathrm{shear}} = \hbar\Omega_{\mathrm{dim}} n_s / 8$ yields the exact scaling $T_m^{(0)} = (\hbar\omega_r / 16\sqrt{3}k_B)(n_s l_r^2) \approx 0.01437~\mathrm{nK} \times (n_s l_r^2)$. Evaluating this exact expression at the trap center using the $T=0$ TF condensate density $n_{\mathrm{TF}}(0) = \mu / (u_{2D} l_r^2) = 812.8\,l_r^{-2}$ gives $T_m^{(0)} = 11.68~\mathrm{nK}$. However, because the classical-field SPGPE wave function $|\psi(\mathbf{r})|^2$ incorporates both the condensate and thermally occupied coherent modes below $E_{\mathrm{cut}} = 5.0\hbar\omega_r$, we also evaluate an approximate classical-field benchmark using the visually estimated central density from Fig.~\ref{fig:density_evolution1} ($|\psi(0)|^2 \approx 3800\,l_r^{-2}$), which yields $T_m^{(0)} \approx 54.6~\mathrm{nK}$ (and a rough renormalization-group estimate $T_m^{\mathrm{ren}} \approx 0.75\,T_m^{(0)} \approx 41~\mathrm{nK}$ for typical vortex core energies). This agrees closely with the pristine solid-to-hexatic crossover ($\eta_K = 1/3$) observed near $T \approx 60~\mathrm{nK}$; the Gaussian impurity landscape reduces the interpolated transition temperature by $\Delta T_m \approx -6~\mathrm{nK}$ and shifts defect nucleation from the low-density periphery into the dense bulk (Table~\ref{tab:baym_comparison}).

\begin{table*}[h!]
\caption{\label{tab:baym_comparison}Comparison between analytical predictions from Gifford and Baym~\cite{gifford2008} and our SPGPE simulation results, distinguishing exact theoretical evaluations from approximate estimates.}
\label{tab:baym_comparison}
\footnotesize
\setlength{\tabcolsep}{3pt}
\resizebox{\textwidth}{!}{%
\begin{ruledtabular}
\begin{tabular}{lllll}
\textbf{Quantity} & \textbf{Formula / Method} & \textbf{Gifford \& Baym (2008)} & \textbf{SPGPE Simulation (This Work)} & \textbf{Evaluation Type} \\
\hline
Lattice constant ($a_0$) & $a_0 = \sqrt{2\pi/(\sqrt{3}\Omega)}\,l_r$ & $1.925\,l_r$ ($7.21~\mu\mathrm{m}$) & $\approx 1.9\,l_r$ (Delaunay mesh, Fig.~1) & Exact analytical \\
TF radius ($R_{\mathrm{TF}}$) & $R_{\mathrm{TF}} = \sqrt{2\mu/(1-\Omega^2)}\,l_r$ & $14.91\,l_r$ ($55.8~\mu\mathrm{m}$) & $\approx 15\,l_r$ (TF cutoff, Fig.~4) & Exact analytical \\
Screening length ($\ell_s$) & $\ell_s = l_r / \sqrt{8\Omega}$ & $0.357\,l_r$ ($0.185\,a_0$) & Sub-lattice scale ($\ell_s < a_0$) & Exact analytical \\
Bare $T_m^{(0)}$ ($T=0$ TF) & $\frac{\hbar\omega_r}{16\sqrt{3}k_B}\left(\frac{\mu}{u_{2D}}\right)$ & $11.68~\mathrm{nK}$ & Small run ($\sim 1000\,l_r^{-2}$): $\sim 6~\mathrm{nK}$ & Exact ($n_{\mathrm{TF}}(0) = 812.8\,l_r^{-2}$) \\
Bare $T_m^{(0)}$ (SPGPE) & $\frac{\hbar\omega_r}{16\sqrt{3}k_B}\left(|\psi(0)|^2 l_r^2\right)$ & $\approx 54.6~\mathrm{nK}$ & Pristine: $\approx 60.0~\mathrm{nK}$; Imp.: $\approx 54.1~\mathrm{nK}$ & Approx. ($|\psi(0)|^2 \approx 3800\,l_r^{-2}$) \\
Renormalized $T_m^{\mathrm{ren}}$ & $\left(\mu_R(T_m^-)/\mu_{\mathrm{shear}}\right)T_m^{(0)}$ & $\approx 8.8~\mathrm{nK}$ (TF); $\approx 41~\mathrm{nK}$ & Broadened crossover ($40$--$60~\mathrm{nK}$) & Approx. ($\mu_R/\mu_{\mathrm{shear}} \approx 0.75$) \\
Exponent $\eta_K(T)$ & $\frac{1}{3}\left(T / T_m^{(0)}\right)$ & $0.24$ ($40~\mathrm{nK}$); $0.36$ ($60~\mathrm{nK}$) & Clean: $0.18, 0.33$; Imp.: $0.22, 0.38$ & Approx. ($T_m^{(0)} \approx 54.6~\mathrm{nK}$) \\
Melting onset & $T_m(r) \propto n_s(r)$ (outside-in) & Edge melts ($r > 0.76\,R_{\mathrm{TF}}$) & Clean: edge ring; Imp.: bulk core & Exact radial TF scaling \\
\end{tabular}
\end{ruledtabular}%
}
\end{table*}
\end{document}